\documentclass[12pt]{article}
\usepackage[letterpaper,margin=1in]{geometry}
\usepackage{graphicx}
\usepackage{amsmath,amsfonts,amssymb,bm}
\usepackage{booktabs,longtable}
\usepackage{xcolor}
\IfFileExists{multirow.sty}{\usepackage{multirow}}{}
\IfFileExists{appendix.sty}{\usepackage[title]{appendix}}{\newenvironment{appendices}{\appendix}{}}
\IfFileExists{setspace.sty}{\usepackage{setspace}}{\linespread{1.5}}

\DeclareMathOperator{\Cov}{Cov}
\DeclareMathOperator{\Var}{Var}

\newcommand{\bfL}{\mathbf{L}}
\newcommand{\bfl}{\mathbf{l}}
\newcommand{\bfZ}{\mathbf{Z}}
\newcommand{\bfz}{\mathbf{z}}

\newcommand{\cG}{\mathcal{G}}
\newcommand{\cU}{\mathcal{U}}
\newcommand{\cF}{\mathcal{F}}
\newcommand{\cB}{\mathcal{B}}
\newcommand{\E}{\mathbb{E}}
\newcommand{\Epi}{\mathbb{E}_{\pi}}
\newcommand{\Varpi}{\Var_{\pi}}
\newcommand{\Covpi}{\Cov_{\pi}}
\newcommand{\ind}{\mathbf{1}}

\newcommand{\bC}{\bar C}
\newcommand{\bT}{\bar T}
\newcommand{\bZ}{\bar Z}

\usepackage{natbib}
\usepackage{amsthm}
\newtheorem{thm}{Theorem}[section]
\newtheorem{defi}{Definition}[section]
\newtheorem{rmk}{Remark}[section]
\newtheorem{prop}{Proposition}[section]
\newtheorem{asm}{Assumption}[section]
\newtheorem{lemma}{Lemma}[section]

\counterwithin{equation}{section}

\usepackage{todonotes}

\allowdisplaybreaks

\title{Identification and Estimation of Endogenous Link Effects under Partition Design}
\author{Lin Chen%
	\thanks{Department of Economics, Vanderbilt University, Email: lin.chen@vanderbilt.edu}}
\date{}

\begin{document}

\maketitle

\addcontentsline{toc}{section}{Abstract}
{
\centerline{\textbf{Abstract}}\setlength{\baselineskip}{6.8mm}
This paper studies the effect of a link between two units on an outcome of the pair when units are randomly assigned to groups. Same-group status is a natural instrument for the link. However, an assignment to groups changes many links at the same time, and these other links may also affect the outcome. We show that same-group status then identifies the direct effect of the link plus a multiple of the spillover effect from the other links. To separate the two effects, we use the expected link and the expected exposure to the other links given the assignment, and we subtract from each its mean over the known design. These two instruments identify the two effects under a rank condition. When the exposure is the number of common friends and groups have equal size, we derive the instruments in closed form and propose an estimator that is easy to compute. The estimator is asymptotically normal when there are many groups of fixed size and links across groups are sparse.


}

\newpage

\section{Introduction}\label{sec:intro}

Many questions in economics concern the effect of social ties on behavior and opinions. For example, a friendship between two students may reduce the difference between their political opinions. This effect is difficult to estimate because people choose their relationships. Two students may become friends because they already hold similar opinions. Therefore, a comparison of friends with other pairs does not give the effect of friendship.

Random assignment to groups offers a source of exogenous variation because two students who share a group are more likely to become friends. \citet{algan2026friendship} use this variation and take same-group status as an instrument for friendship. This strategy requires that sharing a group affects the outcome of a pair only through the link of that pair. However, an assignment to groups changes many links at the same time. If two students share a group, then they also share it with every other member of the group, and both students are more likely to become friends with these members. These other links may also affect the outcome of the pair. In this case, we show that same-group status identifies the direct effect of the link plus a multiple of the spillover effect from the other links.

To address this problem, this paper uses the same assignment to identify the two effects separately. Following the literature on causal inference in networks \citep[e.g.,][among others]{aronow2017estimating}, we summarize the other links by an exposure mapping. The link and the exposure are both endogenous because people choose their friends, so we need two instruments. Since the assignment is random and its design is known, every function of the assignment becomes a valid instrument once we recenter it by subtracting its mean over the design \citep{borusyak2023nonrandom}. We show that a recentered function is correlated with the link and the exposure only through their expected values given the assignment. Therefore, we use these two expected values, after recentering, as our instruments, and we compute them from a dyadic link formation model. The instruments remain valid if this model is misspecified, and they identify the two effects under a rank condition.

For estimation, we take the exposure to be the number of common friends, and we consider a uniform random assignment to groups of equal size. We derive the closed forms of the two instruments in this setting. The estimator is easy to compute. We first estimate the formation model, then compute the two instruments, and finally run an instrumental variables regression. We establish the asymptotic normality of the estimator when there are many groups of fixed size and links across groups are sparse.

This paper is closely related to \citet{hoshino2024estimating}, who also study the effect of a dyadic treatment on a dyadic outcome. They use observational data without an instrument, and they assume that only unit-level factors cause the endogeneity of the treatment. In contrast, we use the random assignment to groups, and we allow unobserved factors that are specific to the pair to affect both the link and the outcome. In addition, their main analysis rules out spillovers across pairs, whereas we allow for spillovers through an exposure mapping and estimate them together with the direct effect of the link.

The rest of the paper is organized as follows. Section~\ref{sec:setup} presents the design, the formation of links, and the outcome model. Section~\ref{sec:recenter} gives the identification results. Section~\ref{sec:bridge} derives the instruments in closed form. Section~\ref{sec:estimation} presents the estimator, its asymptotic distribution, and inference. Section~\ref{sec:simulation} reports the simulation results, and Section~\ref{sec:conclusion} concludes. All proofs are in Appendix~\ref{app:proofs}.


\section{Setup}\label{sec:setup}

\subsection{Design and Links}\label{sec:setup:design}
There are $n$ units indexed by $i\in\{1,\dots,n\}$. Pre-treatment information $W=(W_1,\dots,W_n)$ is measured before assignment. Units are then assigned to $G$ labelled groups. A candidate assignment is a map
\[
g:\{1,\dots,n\}\to\{1,\dots,G\},
\]
with $g(i)$ the group of unit $i$ and $m_r(g)=|g^{-1}(r)|$ the size of group $r$, $\sum_rm_r(g)=n$. The assignment partitions the units into the groups $\{1,\dots,G\}$. Let $\cG$ denote the set of all candidate assignments
\begin{equation*}
    \cG=\bigl\{\,g:\{1,\dots,n\}\to\{1,\dots,G\}\,\bigr\}=\{1,\dots,G\}^{\{1,\dots,n\}}.
\end{equation*}
Given an assignment $g$, for a pair $i\neq j$, the same-group indicator is
\[
Z_{ij}=\ind\{g(i)=g(j)\},
\]
which is a function of $g$. When there is little risk of confusion, we suppress the argument of $g$ throughout. Note that for every assignment and all distinct $i,j,k$, the indicators satisfy the transitivity identity
\begin{equation}\label{eq:transitivity}
Z_{ik}\,Z_{jk}=Z_{ij}\,Z_{ik}=Z_{ij}\,Z_{jk}.
\end{equation}
The identity says that sharing a group is an equivalence relation. If $i$ and $j$ share a group, then every third unit shares a group with both of them or with neither. Because $Z_{ij}$ moves together with the other indicators, a partition design is distinct from a design that randomizes each pair, in which the indicators are independent of each other.

The design is the mechanism that draws the assignment. Researchers may use the pre-treatment information, as when groups are stratified or balanced on covariates. 

The assignment $g$ is drawn from $\cG$ according to a known design probability $\pi(\cdot\mid W)$, so that
\[
P(g=g'\mid W)=\pi(g'\mid W)\qquad\text{for every }g'\in\cG.
\]
With this design probability, we define the conditional expectation $\Epi[f(g,W)\mid W]=\sum_{g'\in\cG}f(g',W)\,\pi(g'\mid W)$. Accordingly, we also write $\Varpi$, $\Covpi$ for the corresponding variances and covariances. 

Our leading case is the uniform partition design with equal group sizes. Specifically, $n=Gm$ units are randomly permuted over $n$ labelled slots that are pre-assigned to $G$ groups of $m$ slots each, and $W$ plays no role in this design. Every assignment with $G$ groups of size $m$ is then equally likely. Let
\begin{equation*}
    \cG(m)=\{g'\in\cG:m_r(g')=m\text{ for all }r\}\subseteq \cG,
\end{equation*}
with $\pi(g'\mid W)=\pi(g')$ and
\begin{equation*}
    \pi(g')=\begin{cases}
        1/|\cG(m)| & \text{for } g'\in\cG(m),\\
        0 & \text{otherwise}.
    \end{cases}
\end{equation*}
We call this \textit{uniform design}.

We now discuss how links are formed. Let $L_{ij}$ denote the observed link of pair $(i,j)$. Links are undirected and binary, $L_{ij}=L_{ji}\in\{0,1\}$, with $\bfL=\{L_{ij}\}_{i,j=1,\dots,n}$ denoting the adjacency matrix and $\bfL_{-ij}$ all links other than the $ij$-pair. We also set $L_{ii}=0$ for all $i$.
\begin{asm}[Dyadic formation]\label{asm:F0}
For every pair $(i,j)$,
\[
L_{ij}=\phi(Z_{ij},W_i,W_j,\nu_{ij}),
\]
where $\phi$ is a measurable function with values in $\{0,1\}$ that is symmetric in $(W_i,W_j)$, and $\nu_{ij}=\nu_{ji}$ is the formation shock of the pair.
\end{asm}

Assumption~\ref{asm:F0} is the dyadic model of link formation that is standard in the econometrics of networks, with the same-group status of the pair as an additional argument. In these models, the link of a pair is a function of the characteristics of its two units, observed and unobserved, and of a shock that is specific to the pair. The formation shock $\nu_{ij}$ collects the unobserved terms, and the shocks of two pairs that share a unit may be dependent. For example, two students become friends when the surplus from their friendship exceeds a cost,
\[
L_{ij}=\ind\big\{\alpha(W_i,W_j)+\delta(W_i,W_j)\,Z_{ij}\ge\nu_{ij}\big\}.
\]
Here $\alpha(W_i,W_j)$ captures homophily in pre-treatment characteristics, $\delta(W_i,W_j)$ captures the lower cost of meeting within a group, and the cost $\nu_{ij}$ contains the unobserved sociability of each of the two students and a term that is specific to the pair.

We write $L_{ij}(z)=\phi(z,W_i,W_j,\nu_{ij})$ for the potential link of the pair at same-group status $z\in\{0,1\}$. The observed link is then
\begin{equation*}
    L_{ij}=\sum_{z\in\{0,1\}}\mathbf{1}\{Z_{ij}=z\}L_{ij}(z).
\end{equation*}
We write 
\begin{equation*}
    p_{ij}(z)=P\big(L_{ij}(z)=1\mid W\big)
\end{equation*}
for the link probability at same-group status $z$. With this notation, we define $a_{ij}=p_{ij}(0)$ and $\gamma_{ij}=p_{ij}(1)-p_{ij}(0)$ as baseline link probability and link response, respectively.

\subsection{Outcome Model}\label{sec:setup:po}
In the context of networks, other links may also affect the outcome of the pair, in addition to the direct effect of its own link. Thus, following the literature on causal inference in networks \citep[e.g.,][among others]{aronow2017estimating}, we introduce the \textit{exposure mapping}, a low-dimensional statistic that summarizes how other links enter the pair outcome. We give a formal definition below.

\begin{defi}[Exposure mapping]\label{def:T}
The exposure mapping of pair $(i,j)$ is a known measurable function $T_{ij}(\bfl_{-ij},W)\in\mathcal T_{ij}\subseteq\mathbb R$ of the other links and the pre-treatment information.
\end{defi}

The exposure mapping is known to the researcher in the sense that they can compute $T_{ij}$ from the observed network and $W$. The leading case throughout is the common-friend count, $T_{ij}(\bfl_{-ij},W)=C_{ij}(\bfl_{-ij}):=\sum_{k\neq i,j}l_{ik}l_{jk}$, so that $T_{ij}=C_{ij}:=\sum_{k\neq i,j}L_{ik}L_{jk}$ and $\mathcal T_{ij}=\{0,1,\dots,n-2\}$. 

We consider the \textit{correctly specified} exposure mapping. Accordingly, the potential outcomes are indexed by the pair's own link and by its exposure, $Y_{ij}(\ell,t)$. We consider the following potential outcome model with covariates $X_{ij}=x(W_i,W_j)\in\mathbb R^{d_X}$ generated from pre-treatment characteristics, with $x(\cdot,\cdot)$ symmetric in $(i,j)$ and including a constant.

\begin{asm}[Linear potential outcome]\label{asm:O1}
For every pair $(i,j)$, every $\ell\in\{0,1\}$, and every $t\in\mathcal T_{ij}$,
\[
Y_{ij}(\ell,t)=\beta\,\ell+\eta\,t+X_{ij}'\alpha_Y+u_{ij},
\]
with $\E[u_{ij}\mid X_{ij}]=0$.
\end{asm}
Assumption~\ref{asm:O1} adds a restriction that the direct link effect and exposure enter linearly and are additively separable from each other. On the other hand, we do not impose any restriction on the dependence between $u_{ij}$ and $\nu_{ij}$. This setting allows selection into the link and into the exposure on unobservables (a pair that links easily may have a high outcome shock). The observed outcome is therefore $Y_{ij}=\sum_{\ell,t}\mathbf{1}\{L_{ij}=\ell,T_{ij}=t\}Y_{ij}(\ell,t)$. Under Assumption~\ref{asm:O1}, it is
\begin{equation}\label{eq:outcome}
Y_{ij}=\beta L_{ij}+\eta T_{ij}+X_{ij}'\alpha_Y+u_{ij}.
\end{equation}
We assume throughout that $T_{ij}$, $u_{ij}$, and $X_{ij}$ have finite second moments.

The model has three random elements. They are the pre-treatment information $W$, the assignment $g$, and the unobservable primitives $\cU=\big(\{u_{ij}\}_{i<j},\,\nu\big)$, where $\nu=\{\nu_{ij}\}_{i<j}$ collects the formation shocks. Every other variable is a function of these three. Specifically, same-group status $Z_{ij}$ is a function of $g$, and the covariates $X_{ij}$ are a function of $W$. The link $L_{ij}$ is a function of $(g,W,\nu)$ by Assumption~\ref{asm:F0}, and the exposure $T_{ij}$ is a function of the other links and $W$. Therefore, the outcome $Y_{ij}$ in \eqref{eq:outcome} is a function of $(g,W,\cU)$. We now discuss the implications of the randomized partition design.
\begin{asm}[Design independence]\label{asm:O2}
$\cU\perp g\mid W$.
\footnote{Note that $g$ is also a random variable taking values in $\cG$.}
\end{asm}
We use two expectations. The usual expectation $\E$ is taken over all random elements, namely $W$, the assignment $g$, and the shocks $\cU$. The design expectation $\Epi[\cdot\mid W]$ is taken over the assignment alone with $W$ fixed, and it is computable from the known design. For a function of $(g,W)$, the two agree by the definition of the design probability, so that $\E[f(g,W)\mid W]=\Epi[f(g,W)\mid W]$. For a variable $A$ that also depends on the shocks, such as the link or the outcome, $\E[A\mid W]=\Epi\big[\E[A\mid g,W]\mid W\big]$. The inner expectation is over the shocks, and by Assumption~\ref{asm:O2} their distribution given $(g,W)$ is their distribution given $W$.

\begin{asm}[Correctly specified outcome equation]\label{asm:O3}
$\E[u_{ij}\mid W]=0$ for every pair.
\end{asm}
Assumption~\ref{asm:O3} strengthens the mean restriction of Assumption~\ref{asm:O1}. It asserts that after controlling for $X_{ij}$, the pre-treatment information $W$ does not affect the outcome through any other channel. The causal estimands of interest are the direct effect and the spillover effect in the following definition.
\begin{defi}[Direct and spillover effects]\label{def:estimands}
The direct effect of the link is 
\begin{equation*}
    \beta=Y_{ij}(1,t)-Y_{ij}(0,t),
\end{equation*}
for all $(i,j)$ and $t$. Likewise, the spillover effect per unit change of exposure is
\begin{equation*}
    \eta=Y_{ij}(\ell,t+1)-Y_{ij}(\ell,t),
\end{equation*}
for all $(i,j)$, $\ell$, and $t$.
\end{defi}

\section{Identification}\label{sec:recenter}
This section studies what a partition design identifies about the direct effect $\beta$ and the spillover $\eta$. Section~\ref{sec:setup:naive} characterizes the estimand of same-group status as a single instrument. Section~\ref{sec:recenter:instruments} adds the exposure to the equation and constructs two instruments that identify $\beta$ and $\eta$ jointly. We state the results for a general exposure mapping, and we illustrate them with the number of common friends.

\subsection{Same-Group Instrument}\label{sec:setup:naive}
As a benchmark, we consider the strategy of \citet{algan2026friendship}, who use same-group status as a single instrument. Their outcome equation is \eqref{eq:outcome} with $\eta=0$, so that the assignment affects the pair outcome only through the link of the pair. Here, we characterize what same-group status identifies when $\eta$ is not restricted.

The design may use the pre-treatment information, so some pairs may be more likely to share a group than others. The design mean of same-group status is
\[
\bZ_{ij}(W):=\Epi[Z_{ij}\mid W]=\sum_{g'\in\cG:\,g'(i)=g'(j)}\pi(g'\mid W),
\]
which is the probability that the pair shares a group. Pairs with a high probability may have different outcomes for reasons other than the link. For example, suppose that groups are stratified by the type of admission. Two students with the same type are then more likely to share a group, and they may also hold more similar opinions. To remove this source of bias, we follow \citet{borusyak2023nonrandom} and recenter same-group status on its design mean,
\begin{equation}\label{eq:qZ}
q_{Z,ij}:=Z_{ij}-\bZ_{ij}(W).
\end{equation}
The recentered instrument has design mean zero for every pair. Therefore, it is uncorrelated with the covariates and with the outcome shock under every design. We call the IV regression of $Y_{ij}$ on $L_{ij}$ with the instrument $q_{Z,ij}$ the benchmark regression. Its estimand is
\begin{equation}\label{eq:betaZ}
\beta^{Z}:=\frac{\E[q_{Z,ij}\,Y_{ij}]}{\E[q_{Z,ij}\,L_{ij}]}.
\end{equation}
We now ask whether this estimand is the direct effect $\beta$.

The estimand $\beta^{Z}$ depends on how the link and the exposure move with the assignment. We define the expected link and the expected exposure given the assignment,
\begin{align}
p_{ij}(g,W)&=\E\big[L_{ij}\,\big|\,g,W\big],\label{eq:pbar}\\
\bT_{ij}(g,W)&=\E\big[T_{ij}\,\big|\,g,W\big].\label{eq:Tbar}
\end{align}
They are the link and the exposure averaged over the formation shocks, with the assignment and the pre-treatment information held fixed. Both are deterministic functions of $(g,W)$. We also write $\bfZ_{-ij}=\{Z_{kl}:\{k,l\}\neq\{i,j\}\}$ for the same-group indicators of the other pairs. Recall that $a_{ij}$ and $\gamma_{ij}$ are baseline link probability and link response, respectively.

\begin{lemma}[Expected regressors]\label{lem:response}
Let Assumptions~\ref{asm:F0} and~\ref{asm:O2} hold.
\begin{enumerate}
\item[(i)] For every pair, $p_{ij}(g,W)=p_{ij}(Z_{ij})=a_{ij}+\gamma_{ij}Z_{ij}$.
\item[(ii)] For every pair, there is a function $\bar t_{ij}$ such that $\bT_{ij}(g,W)=\bar t_{ij}(\bfZ_{-ij},W)$.
\end{enumerate}
\end{lemma}

Part (i) says that the assignment moves the expected link of a pair only through the same-group status of that pair. Part (ii) says that the assignment moves the expected exposure of a pair only through the same-group statuses of the other pairs, because the exposure is a function of the other links. Therefore, the same-group status of the pair is related to its expected exposure only through the relation between $Z_{ij}$ and $\bfZ_{-ij}$. We measure this relation by the change of the expected exposure when the pair is placed in the same group. For a pair with $0<\bZ_{ij}(W)<1$, the change is
\begin{equation}\label{eq:tau}
\tau_{ij}(W)=\Epi[\bT_{ij}\mid Z_{ij}=1,W]-\Epi[\bT_{ij}\mid Z_{ij}=0,W]=\frac{\Covpi(Z_{ij},\bT_{ij}\mid W)}{\Varpi(Z_{ij}\mid W)},
\end{equation}
where the second equality holds because $Z_{ij}$ is binary.

We now examine how a change in same-group status affects the outcome. Recall that the outcome equation \eqref{eq:outcome} is
\begin{equation*}
    Y_{ij}=\beta L_{ij}+\eta T_{ij}+X_{ij}'\alpha_Y+u_{ij}.
\end{equation*}
We take the conditional expectation given $Z_{ij}=z$ and $W$, and we compare $z=1$ with $z=0$. The covariates $X_{ij}$ are functions of $W$, and the conditional mean of $u_{ij}$ does not depend on $z$ by Assumption~\ref{asm:O2}, so both terms cancel in the difference. The difference in the mean of the link is $\gamma_{ij}$ by Lemma~\ref{lem:response}(i), and the difference in the mean of the exposure is $\tau_{ij}(W)$ by \eqref{eq:tau} and iterated expectations. Therefore,
\begin{equation}\label{eq:pair}
\E[Y_{ij}\mid Z_{ij}=1,W]-\E[Y_{ij}\mid Z_{ij}=0,W]=\beta\,\gamma_{ij}+\eta\,\tau_{ij}(W).
\end{equation}
When the pair is assigned to the same group, its expected link changes by $\gamma_{ij}$, and its expected exposure changes by $\tau_{ij}(W)$. The computation shows that the comparison contains both the direct effect and the spillover. The estimand $\beta^{Z}$ combines these comparisons over all pairs. We summarize this result in the following proposition.

\begin{prop}[Estimand of the same-group instrument]\label{prop:omit}
Suppose Assumptions~\ref{asm:F0}-\ref{asm:O2} hold, and suppose that $0<\bZ_{ij}(W)<1$ and $\E[q_{Z,ij}L_{ij}]\neq0$. Then
\[
\beta^{Z}=\beta+\eta\,\lambda,
\]
where $\lambda:=\frac{\E[q_{Z,ij}T_{ij}]}{\E[q_{Z,ij}L_{ij}]}
=\frac{\E\big[\Varpi(Z_{ij}\mid W)\,\tau_{ij}(W)\big]}{\E\big[\Varpi(Z_{ij}\mid W)\,\gamma_{ij}\big]}.$
\end{prop}

The coefficient $\lambda$ is the estimand of the same IV regression with $T_{ij}$ in place of $Y_{ij}$. Therefore, $\eta\,\lambda$ is the omitted-variable bias from leaving the exposure out of the regression. 
Based on Proposition~\ref{prop:omit}, the benchmark regression identifies $\beta$ if and only if $\eta=0$ or $\lambda=0$. The first condition is the restriction $\eta=0$ in the outcome equation of \citet{algan2026friendship}, and under this restriction $\beta^{Z}$ is the effect of the friendship. If neither condition holds, the benchmark regression identifies the composite $\beta+\eta\,\lambda$ instead of $\beta$. 

Whether $\lambda$ is different from zero depends on $\tau_{ij}(W)$. Let $\pi_{ij}(\bfz^\circ\mid z,W)=P(\bfZ_{-ij}=\bfz^\circ\mid Z_{ij}=z,W)$ be the design probability of a configuration $\bfz^\circ$ of the other indicators. By Lemma~\ref{lem:response}(ii) and \eqref{eq:tau},
\begin{equation}\label{eq:tau-sum}
\tau_{ij}(W)=\sum_{\bfz^\circ}\bar t_{ij}(\bfz^\circ,W)\,\big\{\pi_{ij}(\bfz^\circ\mid1,W)-\pi_{ij}(\bfz^\circ\mid0,W)\big\}.
\end{equation}  
In a partition design, the transitivity identity \eqref{eq:transitivity} ties this distribution to $Z_{ij}$. If $i$ and $j$ share a group, then every third unit shares a group with both of them or with neither, so that $Z_{ik}=Z_{jk}$ for every $k$. In contrast, if $i$ and $j$ do not share a group, then no third unit shares a group with both, so that $Z_{ik}Z_{jk}=0$ for every $k$. Therefore, the expected exposure generally changes with $Z_{ij}$, so that $\lambda$ is in general different from zero and $\beta^{Z}$ contains the spillover. This dependence is a distinct feature of partition designs.

\subsection{Two Instruments}\label{sec:recenter:instruments}

To separate $\beta$ from $\eta$, the exposure has to enter the equation. However, the realized exposure is not a valid control, because it is built from the other links, and their formation shocks may be correlated with the outcome shock. Therefore, both the link and the exposure are endogenous, and we need two instruments. In this subsection, we first characterize the instruments that the design provides. We then construct one instrument for each regressor, and we show that the two instruments together remove the bias in Proposition~\ref{prop:omit}.

Let $e_{ij}$ denote the part of the outcome that the link and the exposure do not explain,
\[
e_{ij}:=Y_{ij}-\beta L_{ij}-\eta T_{ij}=X_{ij}'\alpha_Y+u_{ij}.
\]
The residual contains neither the link nor the exposure, so the argument that makes same-group status exogenous applies to every function of $(g,W)$.

\begin{lemma}[Design orthogonality]\label{lem:decomp}
Let Assumptions~\ref{asm:F0} and~\ref{asm:O2} hold and let $f_{ij}$ be square-integrable and $(g,W)$-measurable. Then
\begin{enumerate}
\item[(i)] $\E\big[f_{ij}\,\{L_{ij}-p_{ij}(g,W)\}\big]=0$ and $\E\big[f_{ij}\,\{T_{ij}-\bT_{ij}(g,W)\}\big]=0$;
\item[(ii)] $\E[f_{ij}\,u_{ij}]=\E[f_{ij}\,\mu_{ij}(W)]$, where $\mu_{ij}(W)=\E[u_{ij}\mid W]$;
\item[(iii)] If in addition $\Epi[f_{ij}\mid W]=0$, then under Assumption~\ref{asm:O1}
\begin{equation}\label{eq:design-moment}
\E\big[f_{ij}\,e_{ij}\big]=0.
\end{equation}
\end{enumerate}
\end{lemma}

Part (i) says that a function of the assignment is related to the link and to the exposure only through their expected values given the assignment. The remaining variation in the two regressors comes from the formation shocks, which are independent of the assignment given $W$. Part (ii) says that such a function is related to the outcome shock only through the conditional mean $\mu_{ij}(W)$, again because the shock is independent of the assignment given $W$. Part (iii) gives the validity of the instruments. The covariates and $\mu_{ij}(W)$ depend only on $W$, so a function with design mean zero is uncorrelated with both of them \citep{borusyak2023nonrandom}. Therefore, it is uncorrelated with the residual. The lemma does not restrict the dependence between the outcome shock and the formation shocks. 

By Lemma~\ref{lem:decomp}(iii), a class of valid instruments for pair $(i,j)$ is
\[
\cF_{ij}=\big\{f_{ij}(g,W):\ \E[f_{ij}^2]<\infty,\ \ \Epi[f_{ij}\mid W]=0\big\}.
\]
We obtain a member of this set from any function of the assignment by subtracting its design mean, which is computable because the design is known. For example, recentered same-group status $q_{Z,ij}$ is the member that comes from $Z_{ij}$.

We now construct an instrument for each of the two endogenous regressors. We write $R_{ij}=(L_{ij},T_{ij})'$ for the regressors and $\bar R_{ij}(g,W)=\big(p_{ij}(g,W),\bT_{ij}(g,W)\big)'$ for their expected values given the assignment. By Lemma~\ref{lem:decomp}(i), an instrument is correlated with the regressors only through these expected values. Therefore, we use the expected link and the expected exposure as the instruments, and we recenter each on its design mean.

\begin{defi}[Instruments]\label{def:instruments}
The link instrument and the exposure instrument of pair $(i,j)$ are the expected link and the expected exposure given the assignment, each recentered on its design mean
\[
q_{L,ij}=p_{ij}(g,W)-\Epi[p_{ij}\mid W],\qquad
q_{T,ij}=\bT_{ij}(g,W)-\Epi[\bT_{ij}\mid W].
\]
Write $q_{ij}=(q_{L,ij},q_{T,ij})'$, write
\[
\Sigma_{ij}(W)=\Varpi\big(\bar R_{ij}\mid W\big)=
\begin{pmatrix}\Varpi(p_{ij}\mid W)&\Covpi(p_{ij},\bT_{ij}\mid W)\\[2pt] \Covpi(p_{ij},\bT_{ij}\mid W)&\Varpi(\bT_{ij}\mid W)\end{pmatrix}
\]
for the design covariance matrix of the two expected regressors, and let $M:=\E[q_{ij}R_{ij}']$.
\end{defi}

To see how the two instruments remove the bias, multiply \eqref{eq:outcome} by each of them and take expectations. By Lemma~\ref{lem:decomp}(iii),
\begin{equation}\label{eq:moment-class}
\begin{aligned}
\E[q_{L,ij}Y_{ij}]&=\beta\,\E[q_{L,ij}L_{ij}]+\eta\,\E[q_{L,ij}T_{ij}],\\
\E[q_{T,ij}Y_{ij}]&=\beta\,\E[q_{T,ij}L_{ij}]+\eta\,\E[q_{T,ij}T_{ij}].
\end{aligned}
\end{equation}
The benchmark regression uses a single equation of this form. One equation cannot determine two coefficients, so the spillover remains in the estimand as the term $\eta\,\lambda$. With two instruments, there are two equations, and they determine both coefficients when the matrix $M$ is nonsingular. The following theorem states this result.

\begin{thm}[Validity and Identification]\label{thm:validE}
Let Assumptions~\ref{asm:F0}-\ref{asm:O2} hold and let $q_{ij}=(q_{L,ij},q_{T,ij})'$ be as in Definition~\ref{def:instruments}. Then we have
\begin{enumerate}
\item[(i)] $\Epi[q_{L,ij}\mid W]=\Epi[q_{T,ij}\mid W]=0$, so that both instruments belong to $\cF_{ij}$.
\item[(ii)] $\E[q_{L,ij}\,e_{ij}]=\E[q_{T,ij}\,e_{ij}]=0$.
\item[(iii)] $\E[q_{ij}Y_{ij}]=M\,(\beta,\eta)'$, and $M=\E[\Sigma_{ij}(W)]$, that is,
\begin{align*}
&\E[q_{L,ij}L_{ij}]=\E\big[\Varpi(p_{ij}\mid W)\big],\\ &\E[q_{T,ij}T_{ij}]=\E\big[\Varpi(\bT_{ij}\mid W)\big],\\
&\E[q_{L,ij}T_{ij}]=\E[q_{T,ij}L_{ij}]=\E\big[\Covpi(p_{ij},\bT_{ij}\mid W)\big],
\end{align*}
so that $M$ is symmetric and positive semidefinite.
\item[(iv)] if $M$ is nonsingular,
\begin{equation}\label{eq:joint}
\begin{pmatrix}\beta\\ \eta\end{pmatrix}=M^{-1}\,\E[q_{ij}Y_{ij}].
\end{equation}
\end{enumerate}
\end{thm}

Part (iv) is the identification result, and \eqref{eq:joint} is the estimand of this paper. It is the coefficient of a just-identified IV regression of $Y_{ij}$ on $(L_{ij},T_{ij})$ with the instruments $(q_{L,ij},q_{T,ij})$. The exposure now has its own coefficient, so the coefficient on the link is $\beta$ and not $\beta+\eta\,\lambda$.

Note that parts (i) and (ii) do not depend on the formation model.  If the model is misspecified, the instruments computed from it at a given parameter value are still recentered functions of $(g,W)$, so they remain valid. In this case, $M=\E[q_{ij}R_{ij}']$ is in general not equal to $\E[\Sigma_{ij}(W)]$, but $\beta$ and $\eta$ are still identified by \eqref{eq:joint} if $M$ is nonsingular. Therefore, the formation model matters for the rank condition and for the strength of the instruments, but not for their validity.

\section{Constructing the Instruments}\label{sec:bridge}

Theorem~\ref{thm:validE} establishes identification of $(\beta,\eta)$ with the recentered expected link and the recentered expected exposure as instruments. However, the theorem does not say how to compute the two instruments from data. The computation requires two parts. First, the expected exposure depends on the exposure mapping, so we need to specify it. Second, the recentering requires the design mean. For a general design, the design mean is computed from draws of the assignment, whereas under uniform design it has a closed form.

In this section, we take the exposure to be the number of common friends, $T_{ij}=C_{ij}$, and we take the design to be uniform design. The first choice gives the expected exposure as a sum over third parties. The second choice gives its design mean in terms of two constants. Together, they give the two instruments in closed form.

We start with the expected link. By Lemma~\ref{lem:response}(i),
\[
p_{ij}(g,W)=a_{ij}+\gamma_{ij}Z_{ij}.
\]
Hence, the expected link depends on the assignment only through the same-group status of the pair, and it requires only the baseline $a_{ij}$ and the link response $\gamma_{ij}$ from the formation model. For instance, in the example after Assumption~\ref{asm:F0}, suppose that the distribution function $F$ of the cost $\nu_{ik}$ does not depend on $W$. Then
\[
a_{ik}=F\big(\alpha(W_i,W_k)\big),\qquad \gamma_{ik}=F\big(\alpha(W_i,W_k)+\delta(W_i,W_k)\big)-F\big(\alpha(W_i,W_k)\big).
\]
The link probability may be a logit, a probit, or a linear probability model, and the results of this section do not depend on this choice.

On the other hand, the expected exposure requires more from the formation model because it depends on two links for each third party. With $T_{ij}=C_{ij}$, the expected exposure is the expected number of common friends
\[
\bC_{ij}(g,W):=\E[C_{ij}\mid g,W]=\sum_{k\ne i,j}P\big(L_{ik}=1,\,L_{jk}=1\,\big|\,g,W\big).
\]

For a third party $k\ne i,j$ and $z,z'\in\{0,1\}$, we define the co-link probability as a function of $Z_{ik}$ and $Z_{jk}$
\[
\psi_{ij,k}(z,z')=P\big(L_{ik}(z)=1,\,L_{jk}(z')=1\,\big|\,W\big),
\]
and we write $\psi^{zz'}_{k}=\psi_{ij,k}(z,z')$ when the pair is fixed. It is the probability that $k$ is linked to both $i$ and $j$ when the same-group statuses of the pairs $(i,k)$ and $(j,k)$ are $z$ and $z'$. By the symmetry of the two endpoints, $\psi_{ij,k}(z,z')=\psi_{ji,k}(z',z)$. The co-link probability need not be the product of the two link probabilities. For example, a sociable student $k$ is more likely to befriend $i$ and is also more likely to befriend $j$, so the two links are dependent.

The following result writes this expected value in terms of the co-link probabilities.

\begin{prop}[Partition decomposition of the expected number of common friends]\label{prop:decomp}
Let Assumptions~\ref{asm:F0} and~\ref{asm:O2} hold. For every pair $(i,j)$ and every third party $k\ne i,j$,
\begin{equation}\label{eq:colink}
\E[L_{ik}L_{jk}\mid g,W]=\psi_{ij,k}(Z_{ik},Z_{jk}).
\end{equation}
Hence, for any assignment $g$ and summing over $k\ne i,j$,
\begin{equation}\label{eq:Cbar-decomp}
\bC_{ij}(g,W)=\sum_{k}\psi^{00}_{k}
+\sum_{k}\{b_kZ_{ik}+d_kZ_{jk}\}
+Z_{ij}\sum_{k}h_kZ_{ik},
\end{equation}
with weights
\begin{equation}\label{eq:weights}
b_k=\psi^{10}_{k}-\psi^{00}_{k},\quad d_k=\psi^{01}_{k}-\psi^{00}_{k},\quad \text{and } h_k=\psi^{11}_{k}-\psi^{10}_{k}-\psi^{01}_{k}+\psi^{00}_{k}.
\end{equation}
\end{prop}

The decomposition holds because a function of two binary variables is a constant plus two main effects plus an interaction. The first term of \eqref{eq:Cbar-decomp} is the expected number of common friends when no third party shares a group with $i$ or with $j$, and it does not depend on the assignment. In the second term, $b_k$ is the change in the probability that $k$ is a common friend when $k$ is placed in the group of $i$ only, and $d_k$ is the same change for the group of $j$. This term depends on which third parties are in the groups of $i$ and of $j$, whether or not $i$ and $j$ share a group. In the third term, $h_k$ is the additional change when $k$ is placed with both $i$ and $j$. By \eqref{eq:transitivity}, this occurs only when $i$ and $j$ share a group. Hence, the third term is zero for a cross-group pair, and for a same-group pair it is the sum of $h_k$ over the $m-2$ other members of the group.

It remains to compute the design means of the expected link and of the expected exposure under uniform design. The expected link depends on the assignment through $Z_{ij}$. By \eqref{eq:Cbar-decomp}, the expected exposure depends on the assignment through $Z_{ik}$ and $Z_{jk}$ in the second term, and through the product $Z_{ij}Z_{ik}$ in the third term. This product equals one if and only if $i$, $j$, and $k$ share a group. Therefore, the design means require only two probabilities, namely the probability that two given units share a group and the probability that three given units share a group. Under uniform design, these probabilities are the same for all units. For distinct units $i$, $j$, and $k$, we write
\begin{equation}\label{eq:design-constants}
c_1=\Epi[Z_{ij}]=\frac{m-1}{n-1},\qquad c_2=\Epi[Z_{ij}Z_{ik}]=\frac{(m-1)(m-2)}{(n-1)(n-2)},
\end{equation}
because the group of $i$ has $m-1$ other places among the $n-1$ places that $j$ can take, and it then has $m-2$ other places among the $n-2$ places that $k$ can take. In particular, the design mean of same-group status is $\bZ_{ij}(W)=c_1$ for every pair.

The baseline $a_{ij}$, the first term of \eqref{eq:Cbar-decomp}, and the weights are functions of $W$, so they do not vary with the assignment. Hence, the design means are
\[
\Epi[p_{ij}\mid W]=a_{ij}+c_1\,\gamma_{ij},\qquad
\Epi[\bC_{ij}\mid W]=\sum_k\psi^{00}_{k}+c_1\sum_k(b_k+d_k)+c_2\sum_kh_k.
\]
Subtracting them from the expected link and from the expected exposure gives the two instruments.

\begin{prop}[The two instruments in closed form]\label{prop:closed}
Let Assumptions~\ref{asm:F0} and~\ref{asm:O2} hold, let $T_{ij}=C_{ij}$, and let the design be uniform design. Then
\begin{align*}
q_{L,ij}&=\gamma_{ij}\,(Z_{ij}-c_1),\\
q_{T,ij}&=\sum_{k\ne i,j}\Big\{b_k\,(Z_{ik}-c_1)+d_k\,(Z_{jk}-c_1)+h_k\,(Z_{ij}Z_{ik}-c_2)\Big\},
\end{align*}
where $b_k$, $d_k$, and $h_k$ are the weights \eqref{eq:weights}, and $c_1$ and $c_2$ are the design constants \eqref{eq:design-constants}.
\end{prop}

Proposition~\ref{prop:closed} shows what the instruments use from the formation model. The link instrument uses one link response for each pair, and the exposure instrument uses the three weights \eqref{eq:weights} for each third party. Recentering removes the baseline $a_{ij}$ and the first term of \eqref{eq:Cbar-decomp}. Therefore, the instruments depend on the formation model only through the responses of the link probability and of the co-link probabilities to the assignment.

\section{Estimation}\label{sec:estimation}
The data consists of $N=n(n-1)/2$ pairs with their pair outcomes $Y_{ij}$, the realized network $\bfL$, the realized assignment $g$, and their pre-treatment information $W$. Here, we follow the setting of Section~\ref{sec:bridge}. The exposure is the number of common friends, $T_{ij}=C_{ij}$, and the design is uniform design. We write $\theta_2=(\beta,\eta)'$ for the two coefficients and $R_{ij}=(L_{ij},C_{ij})'$ for the two regressors.

This section estimates $\theta_2$ by the sample analogue of \eqref{eq:joint}, with instruments that are computed from an estimated formation model. Section~\ref{sec:estimation:procedure} gives the procedure. Section~\ref{sec:estimation:generated} derives the asymptotic distribution of the estimator. Section~\ref{sec:estimation:inference} gives the variance estimator and the inference.

\subsection{Procedure}\label{sec:estimation:procedure}
Recall that Proposition~\ref{prop:closed} writes the two instruments in terms of the link response of the pair and the weights of its third parties. Therefore, the procedure requires a network formation model for the link probabilities and for the co-link probabilities. Here, we use a parametric model with two layers. The first is a logit for the link, with $\alpha(W_i,W_k)=X_{ik}'\alpha$, $\delta(W_i,W_k)=X_{ik}'\delta$, and $F(x)=e^x/(1+e^x)$,
\[
a_{ik}=F(X_{ik}'\alpha),\qquad \gamma_{ik}=F\big(X_{ik}'(\alpha+\delta)\big)-a_{ik},\qquad p_{ik}(z)=a_{ik}+\gamma_{ik}z .
\]
The logit gives the probability of each link, but it does not give the joint probability of two links that share a unit. Therefore, the second layer is a separate assumption. It concerns the dependence ratio of the two links \citep{ekholm1995marginal}, which is the ratio of the co-link probability to the product of the two link probabilities. The second layer assumes that this ratio is the same for all triples,
\[
\frac{\psi_{ij,k}(z,z')}{p_{ik}(z)\,p_{jk}(z')}=\kappa_{zz'}\qquad\text{for } z,z'\in\{0,1\},
\]
where $\kappa=(\kappa_{00},\kappa_{10},\kappa_{11})$ has positive components and $\kappa_{01}=\kappa_{10}$. Clearly, $\kappa_{zz'}=1$ under independence. A dependence ratio above one says that a third party who is linked to one unit of the pair is more likely to be linked to the other unit than the product of the two link probabilities implies. For example, a sociable student who has befriended one member of a same-group pair is more likely to have befriended the other member, and then $\kappa_{11}>1$. The restriction of this layer is that the ratios are constant. They depend on the two same-group statuses, but they do not depend on the characteristics of the three units. Accordingly, the co-link probability is
\begin{equation}\label{eq:depratio}
\psi_{ij,k}(z,z')=\kappa_{zz'}\,p_{ik}(z)\,p_{jk}(z').
\end{equation}

The formation parameter is $\theta_1=(\alpha,\delta,\kappa)$. By \eqref{eq:weights} and \eqref{eq:depratio}, the weights are
\begin{equation}\label{eq:weights-kappa}
\begin{aligned}
b_k&=\kappa_{10}\,p_{ik}(1)\,a_{jk}-\kappa_{00}\,a_{ik}a_{jk},\qquad
d_k=\kappa_{10}\,a_{ik}\,p_{jk}(1)-\kappa_{00}\,a_{ik}a_{jk},\\
h_k&=\kappa_{11}\,p_{ik}(1)\,p_{jk}(1)-\kappa_{10}\big\{p_{ik}(1)\,a_{jk}+a_{ik}\,p_{jk}(1)\big\}+\kappa_{00}\,a_{ik}a_{jk},
\end{aligned}
\end{equation}
where $p_{ik}(1)=a_{ik}+\gamma_{ik}$. Hence, the two instruments of Proposition~\ref{prop:closed} are known functions of $(g,W)$ at every value of the formation parameter. 

We write $\theta_1$ for the true value and $\tilde\theta_1$ for a generic value of the formation parameter, and we write $q_{ij}(\tilde\theta_1)=\big(q_{L,ij}(\tilde\theta_1),\,q_{T,ij}(\tilde\theta_1)\big)'$ for the two instruments at the value $\tilde\theta_1$. The procedure has four steps. The first two steps estimate the formation parameter, the third step computes the instruments, and the fourth step is an instrumental variables regression.

\begin{enumerate}
\item[\textbf{Step 1.}] \emph{Link probabilities.} We fit the logit of $L_{kl}$ on $(X_{kl},\,Z_{kl}X_{kl})$ over all $N$ pairs by maximum likelihood. This gives $(\hat\alpha,\hat\delta)$, and for every pair we set
\[
\hat a_{ik}=F(X_{ik}'\hat\alpha),\qquad \hat\gamma_{ik}=F\big(X_{ik}'(\hat\alpha+\hat\delta)\big)-\hat a_{ik},\qquad \hat p_{ik}(z)=\hat a_{ik}+\hat\gamma_{ik}z .
\]

\item[\textbf{Step 2.}] \emph{Dependence ratios.} For each configuration of the two same-group statuses, we divide the number of realized co-links by the sum of the products of the fitted link probabilities,
\[
\hat\kappa_{zz'}=\frac{\sum_{k}\sum_{i<j}\ind\{(Z_{ik},Z_{jk})\in\mathcal Z_{zz'}\}\,L_{ik}L_{jk}}{\sum_{k}\sum_{i<j}\ind\{(Z_{ik},Z_{jk})\in\mathcal Z_{zz'}\}\,\hat p_{ik}(Z_{ik})\,\hat p_{jk}(Z_{jk})},
\]
where the inner sums are over pairs with $i,j\ne k$, $\mathcal Z_{00}=\{(0,0)\}$, $\mathcal Z_{11}=\{(1,1)\}$, and $\mathcal Z_{10}=\{(1,0),(0,1)\}$. We then set $\hat b_k$, $\hat d_k$, and $\hat h_k$ by \eqref{eq:weights-kappa} at $\hat\theta_1=(\hat\alpha,\hat\delta,\hat\kappa)$.

\item[\textbf{Step 3.}] \emph{The two instruments.} We compute the design constants $c_1$ and $c_2$ of \eqref{eq:design-constants} from $(m,G)$. We then set
\begin{gather*}
\hat q_{L,ij}=\hat\gamma_{ij}\,(Z_{ij}-c_1),\\
\hat q_{T,ij}=\sum_{k\ne i,j}\Big\{\hat b_k\,(Z_{ik}-c_1)+\hat d_k\,(Z_{jk}-c_1)+\hat h_k\,(Z_{ij}Z_{ik}-c_2)\Big\},
\end{gather*}
so that $q_{ij}(\hat\theta_1)=(\hat q_{L,ij},\hat q_{T,ij})'$.

\item[\textbf{Step 4.}] \emph{Instrumental variables regression.} Let $\tilde Y_{ij}$ and $\tilde R_{ij}$ be the residuals of the least-squares regressions of $Y_{ij}$ and of each component of $R_{ij}$ on $X_{ij}$ over the $N$ pairs, where $X_{ij}$ includes a constant. The estimator is
\begin{equation}\label{eq:thetahat}
\hat\theta_2=\begin{pmatrix}\hat\beta\\ \hat\eta\end{pmatrix}
=\Big(\sum_{i<j}q_{ij}(\hat\theta_1)\,\tilde R_{ij}'\Big)^{-1}\sum_{i<j}q_{ij}(\hat\theta_1)\,\tilde Y_{ij},
\end{equation}
which is the sample analogue of \eqref{eq:joint} after the covariates are partialled out. By the Frisch-Waugh-Lovell theorem, $\hat\theta_2$ is the coefficient vector on $(L_{ij},C_{ij})$ in the instrumental variables regression of $Y_{ij}$ on $(L_{ij},C_{ij},X_{ij})$ with instruments $(\hat q_{L,ij},\hat q_{T,ij},X_{ij})$, in which the covariates serve as their own instruments.
\end{enumerate}

The consistency of $\hat\theta_2$ does not rely on residualizing $Y_{ij}$ and $R_{ij}$ against $X_{ij}$ (Remark~\ref{rmk:nopartial} in Appendix~\ref{app:proofs:est}). If Step~4 did not partial out the covariates, the term $X_{ij}'\alpha_Y$ of \eqref{eq:outcome} would remain in the error term. The instruments would stay valid, because they have design mean zero given $W$ and are therefore uncorrelated with this term. However, the term would add to the variance of the estimator. Thus, we partial out $X_{ij}$ in the implementation.

\subsection{Asymptotic Properties}\label{sec:estimation:generated}
In this subsection, we show that $\hat\theta_2$ is consistent, and we derive its limit distribution, when there are many groups of fixed size and the links across groups are sparse.

We first write out the form of $\hat\theta_2-\theta_2$. By \eqref{eq:outcome}, $Y_{ij}-R_{ij}'\theta_2=X_{ij}'\alpha_Y+u_{ij}$. Partialling out the covariates removes the first term and leaves
\begin{equation*}
    \tilde Y_{ij}=\tilde R_{ij}'\theta_2+\tilde u_{ij},
\end{equation*}
with $\tilde u_{ij}=u_{ij}-X_{ij}'\hat c$ and $\hat c=\Big(\sum_{k<l}X_{kl}X_{kl}'\Big)^{-1}\sum_{k<l}X_{kl}\,u_{kl}$, where $\tilde u_{ij}$ is the least-squares residual of the outcome shock on the covariates. Substituting in \eqref{eq:thetahat} gives
\begin{equation}\label{eq:thetahat-error}
\hat\theta_2-\theta_2=\Big(\sum_{i<j}q_{ij}(\hat\theta_1)\,\tilde R_{ij}'\Big)^{-1}\sum_{i<j}q_{ij}(\hat\theta_1)\,\tilde u_{ij}.
\end{equation}
Hence, the estimation error is the inverse of a matrix times a score. The score is built from the outcome shock, which contains neither the link nor the exposure. The two regressors appear only in the matrix. The rate of convergence follows from the order of the matrix and the order of the score. The limit distribution requires in addition a central limit theorem for the score.

We impose three conditions. The first describes the dependence between the shocks, the second bounds the link probabilities, and the third bounds the error of the estimated formation parameter.

\begin{asm}[Shock structure]\label{asm:S}
Conditional on $W$,
\begin{enumerate}
\item[(i)] the node shocks $\{\xi_i\}_{i\le n}$ and the pair shocks $\{\xi_{ij}\}_{i<j}$ are mutually independent, and they are independent of $g$;
\item[(ii)] the link $L_{ij}$ is a function of $(Z_{ij},W_i,W_j,\xi_i,\xi_j,\xi_{ij})$, which is the same for all pairs and symmetric in the two units;
\item[(iii)] the outcome shock $u_{ij}$ is a function of $(\xi_i,\xi_j,\xi_{ij},W)$, with $\E[u_{ij}^4\mid W]\le C_u<\infty$.
\end{enumerate}
\end{asm}

Assumption~\ref{asm:S} specializes Assumptions~\ref{asm:F0} and~\ref{asm:O2}. The formation shock $\nu_{ij}$ is a function of $(W_i,W_j,\xi_i,\xi_j,\xi_{ij})$. The shocks $\nu_{ik}$ and $\nu_{jk}$ are then dependent through $\xi_k$. A node shock enters every link and every outcome of its unit. The assumption allows three kinds of dependence. Outcome shocks of pairs that share a unit may be dependent, and so may links that share a unit. Moreover, the links may depend on the outcome shocks, which is selection on unobservables. However, the assumption rules out an outcome shock that is common to the members of a realized group.

The second condition is stated in terms of the link probabilities given the node shocks. We write
$p^\xi_{ij}(z)=P\big(L_{ij}(z)=1\mid W,\xi_i,\xi_j\big)$ for the conditional probability that the potential link at same-group status $z$ equals one. We write $p^\xi_{ij}=P\big(L_{ij}=1\mid g,W,\xi_i,\xi_j\big)$ for the corresponding probability of the observed link. Under Assumption~\ref{asm:S},
\begin{equation*}
    p^\xi_{ij}=\sum_{z\in\{0,1\}}\mathbf{1}\{Z_{ij}=z\}\,p^\xi_{ij}(z).
\end{equation*}
Given the assignment, $W$, and all the node shocks, the links are independent. The link probabilities of Section~\ref{sec:setup:design} and the co-link probabilities of Section~\ref{sec:bridge} are obtained by averaging over the node shocks. For example,
\begin{equation}\label{eq:nodeshock}
p_{ij}(z)=\E\big[p^{\xi}_{ij}(z)\mid W\big].
\end{equation}

\begin{asm}[Regularity]\label{asm:R}
Let $G\to\infty$ with $m\ge3$ fixed.
\begin{enumerate}
\item[(i)] \emph{Bounded degree.} There is a constant $a_{\max}<\infty$ such that $p^{\xi}_{ij}(0)\le a_{\max}/n$ almost surely for every pair.
\item[(ii)] \emph{Regular parametrization.} The link response and the weights are functions $\gamma_{ij}(\tilde\theta_1)$, $b_k(\tilde\theta_1)$, $d_k(\tilde\theta_1)$, and $h_k(\tilde\theta_1)$ of $W$ and of $\tilde\theta_1\in\mathbb R^{d_1}$. They are twice continuously differentiable in $\tilde\theta_1$, and they take their true values at $\theta_1$, which may depend on $n$. On a ball $\mathcal N$ around $\theta_1$ whose radius does not depend on $n$, the functions $\gamma_{ij}(\tilde\theta_1)$ and $h_k(\tilde\theta_1)$ and their first two derivatives are bounded by a constant $C$, and $b_k(\tilde\theta_1)$ and $d_k(\tilde\theta_1)$ and their first two derivatives are bounded by $C/n$.
\item[(iii)] \emph{Covariates.} The first component of $X_{ij}$ is one, $\|X_{ij}\|$ is bounded uniformly over the pairs $(i,j)$ and over $n$, and there is a constant $c>0$ such that the smallest eigenvalue of $N^{-1}\sum_{i<j}X_{ij}X_{ij}'$ is at least $c$ with probability approaching one.
\end{enumerate}
\end{asm}

Part (i) is a bounded-degree condition \citep{graham2024sparse}. The expected number of friends of a student is at most $(m-1)+a_{\max}$, whatever the size of the cohort. For example, a student in a cohort of $1{,}600$ does not have twice as many friends as a student in a cohort of $800$. The bound holds for every value of the node shocks, so it rules out hubs. It is only an upper bound, and it leaves the link probabilities within groups unrestricted. Hence, the network is dense within groups and sparse across groups.

The link probabilities depend on $n$ because the asymptotic experiment is a sequence of samples. Under part (i), the expected link and the expected number of common friends of a cross-group pair are of order $1/n$, whereas those of a same-group pair are of order one. The instruments at the true formation parameter, $q_{ij}=q_{ij}(\theta_1)$, are these expectations after recentering. Hence, they are bounded on the same-group pairs and of order $1/n$ on the cross-group pairs (Lemma~\ref{lem:fbounds} in Appendix~\ref{app:proofs:lemmas}). These bounds determine how much each kind of pair adds to the total variation of the instruments,
\begin{equation}\label{eq:q-split}
\sum_{i<j}\|q_{ij}\|^2=\sum_{i<j:\,Z_{ij}=1}\|q_{ij}\|^2+\sum_{i<j:\,Z_{ij}=0}\|q_{ij}\|^2=O(N_1)+O(1),
\end{equation}
where $N_1=Nc_1=n(m-1)/2$ is the number of same-group pairs. The first sum has $N_1$ terms of order one. The number of terms in the second sum is of order $n^2$, but each term is of order $1/n^2$. Hence, the same-group pairs carry the variation of the instruments, and the effective sample size is $N_1$ and not the number $N$ of all pairs.

Part (ii) is a smoothness condition on the parametrization. Part (iii) is the rank condition for partialling out the covariates.

The last condition concerns the estimator of the formation parameter, and we state it as a high-level condition.

\begin{asm}[Estimation of the formation model]\label{asm:asy}
The estimator of the formation parameter satisfies $\hat\theta_1-\theta_1=o_p\big(N_1^{-1/4}\big)$.
\end{asm}

The condition requires that the formation parameter is estimated at a rate faster than $N_1^{-1/4}$. It does not involve the influence function of $\hat\theta_1$, so any estimator that satisfies it can replace Steps~1 and~2.

We now give the orders of the matrix and of the score in \eqref{eq:thetahat-error}. For the matrix, we define
\begin{equation}\label{eq:Kn}
K_n=N_1^{-1}\sum_{i<j}\Sigma_{ij}(W),
\end{equation}
where $\Sigma_{ij}(W)$ is the design covariance matrix of Definition~\ref{def:instruments}. The instrument $q_{ij}$ is the recentered expected value of $R_{ij}$ given the assignment, so that $\E[q_{ij}R_{ij}'\mid W]=\Sigma_{ij}(W)$. Hence, $N_1K_n$ is the conditional mean of $\sum_{i<j}q_{ij}R_{ij}'$ given $W$. The matrix $K_n$ is a function of $W$, and it is symmetric and positive semidefinite. It is the counterpart of the matrix $M$ of Theorem~\ref{thm:validE}(iii) for the sample at hand, scaled by $1/c_1$. The trace of $K_n$ is the design mean of \eqref{eq:q-split} divided by $N_1$. Hence, $K_n$ is bounded. The matrix of \eqref{eq:thetahat-error} is approximately $N_1K_n$. Therefore, if the smallest eigenvalue of $K_n$ is bounded away from zero, then the inverse of this matrix is $O_p(N_1^{-1})$.

For the score, the counterpart at the true formation parameter and without the adjustment for the covariates is the two-dimensional vector
\begin{equation}\label{eq:AB}
S_n=\sum_{i<j}q_{ij}\,u_{ij}.
\end{equation}
The instruments $q_{ij}$ are functions of $(g,W)$, and $\E[u_{ij}\mid g,W]=0$ under Assumptions~\ref{asm:O2} and~\ref{asm:O3}. Therefore, $S_n$ has mean zero given the assignment. The order of its variance follows from a projection of the outcome shock on the node shocks. Let $u^{i}_{ij}=\E[u_{ij}\mid\xi_i,W]$, $u^{j}_{ij}=\E[u_{ij}\mid\xi_j,W]$, and $r_{ij}=u_{ij}-u^{i}_{ij}-u^{j}_{ij}$. Under Assumption~\ref{asm:S},
\begin{equation}\label{eq:var-two}
\Var(S_n\mid g,W)=\sum_{i}\sum_{j\ne i}\sum_{j'\ne i}q_{ij}q_{ij'}'\,\Cov\big(u^{i}_{ij},u^{i}_{ij'}\,\big|\,W\big)+\sum_{i<j}q_{ij}q_{ij}'\,\E[r_{ij}^2\mid W].
\end{equation}
The first term comes from the node shocks, which make the outcome shocks of two pairs with a unit in common dependent. It is $O(n)$, because the instruments of each of the $n$ units add up to a bounded amount. The second term comes from the part of the outcome shock that is specific to the pair. It is $O(N_1)$ by \eqref{eq:q-split}. Since $N_1=n(m-1)/2$, the two bounds are of the same order. Hence, neither term is negligible in general, and $S_n=O_p(N_1^{1/2})$. Combining the two orders gives the rate of convergence.

\begin{thm}[Rate of convergence]\label{thm:consistency}
Under uniform design, let Assumptions~\ref{asm:O1}, \ref{asm:O3}, \ref{asm:S}, \ref{asm:R}, and~\ref{asm:asy} hold, let $T_{ij}=C_{ij}$, and suppose that there is a constant $c>0$ such that $\lambda_{\min}(K_n)\ge c$ with probability approaching one. Then $\hat\theta_2-\theta_2=O_p\big(N_1^{-1/2}\big)$.
\end{thm}

The eigenvalue condition is the rank condition of Theorem~\ref{thm:validE}(iv) for the sequence of samples. Since $N_1=n(m-1)/2$, the rate is $n^{-1/2}$ in the number of units. The proof shows that the matrix of \eqref{eq:thetahat-error}, divided by $N_1$, is close to $K_n$, so that it is invertible with probability approaching one, and that the score differs from $S_n$ by terms of smaller order.

We turn to the limit distribution. Since $S_n$ has mean zero given the assignment, its variance given $W$ is the design mean of its variance given the assignment. Accordingly, we define
\begin{equation}\label{eq:Omega-n}
\Omega_{S,n}=N_1^{-1}\,\Var\big(S_n\mid W\big)=N_1^{-1}\,\Epi\big[\Var(S_n\mid g,W)\mid W\big].
\end{equation}
This matrix is the variance of $S_n$ per same-group pair, and it is the design mean of \eqref{eq:var-two} divided by $N_1$. We do not assume that $\Omega_{S,n}$ or $K_n$ converges. Instead, we standardize the estimator using the covariance matrix for each \(n\).

\begin{thm}[Asymptotic distribution]\label{thm:asy}
Let the conditions of Theorem~\ref{thm:consistency} hold, suppose that $\lambda_{\min}(\Omega_{S,n})\ge c$ with probability approaching one, and let $V_n=K_n^{-1}\,\Omega_{S,n}\,K_n^{-1}$. Then
\[
V_n^{-1/2}\,\sqrt{N_1}\,(\hat\theta_2-\theta_2)=V_n^{-1/2}\,K_n^{-1}\,N_1^{-1/2}\,S_n+o_p(1)\ \Rightarrow\ N(0,I_2).
\]
\end{thm}

The estimator is centered at $\theta_2$, scaled by $\sqrt{N_1}$, and standardized by $V_n$, and $V_n$ is not required to converge. The two eigenvalue conditions replace the existence of limits. The condition on $\Omega_{S,n}$ holds whenever the condition on $K_n$ holds and the pair-specific part of the outcome shock is not degenerate (Lemma~\ref{prop:cltS}(i) in Appendix~\ref{app:proofs:lemmas}).

The asymptotic variance is the variance of a sum of outcome shocks with the instruments as weights, averaged over the design. Three sources of variation do not contribute to it. First, the estimation of the formation parameter has no first-order effect. The leading term $S_n$ is computed at the true formation parameter. Thus, one can treat the feasible estimator as the oracle estimator, which uses $\theta_1$ in place of $\hat\theta_1$. Second, partialling out the covariates has no first-order effect. Third, the assignment generates no variance by itself, because the score has mean zero given the assignment. The dependence between links enters only through the weights of the instruments and through $K_n$.

\subsection{Inference}\label{sec:estimation:inference}

By Theorem~\ref{thm:asy}, the score is, to first order, the sum $S_n=\sum_{i<j}q_{ij}u_{ij}$ of outcome shocks with mean zero given the assignment. Under Assumption~\ref{asm:S}, the shocks of two pairs are correlated only if the pairs have a unit in common. Therefore, the conditional variance of the score is a sum over all combinations of two pairs $(i,j)$ and $(k,l)$ that have a unit in common, including each pair with itself,
\[
\Var(S_n\mid g,W)=\sum_{i<j}\sum_{k<l}\ind\big\{\{i,j\}\cap\{k,l\}\ne\emptyset\big\}\;q_{ij}q_{kl}'\;\E[u_{ij}u_{kl}\mid W].
\]
We estimate this variance by clustering on units \citep{aronow2015cluster}, replacing the unobserved outcome shocks with the IV residuals from Step~4. Let $\hat e_{ij}=\tilde Y_{ij}-\tilde R_{ij}'\hat\theta_2$, $\hat s_{ij}=\hat s_{ji}=q_{ij}(\hat\theta_1)\,\hat e_{ij}$, and $\hat s_i=\sum_{j\ne i}\hat s_{ij}$. The estimator of $\Omega_{S,n}$ is
\begin{equation}\label{eq:clustervar}
\hat\Omega=N_1^{-1}\Big\{\sum_{i=1}^{n}\hat s_i\,\hat s_i'-\sum_{i<j}\hat s_{ij}\,\hat s_{ij}'\Big\}.
\end{equation}
The first sum counts each pair with itself twice, and the second sum removes this double count. The estimator of $V_n$ is
\begin{equation*}
\hat V=\hat K^{-1}\,\hat\Omega\,\hat K^{-1\prime},
\end{equation*}
where $\hat K=N_1^{-1}\sum_{i<j}q_{ij}(\hat\theta_1)\,\tilde R_{ij}'$ is the matrix of \eqref{eq:thetahat-error} divided by $N_1$. By Theorem~\ref{thm:asy}, no term is needed for the estimation of $\theta_1$ or for the coefficient on the covariates. Appendix~\ref{app:proofs:est} shows that $\hat\Omega-\Omega_{S,n}\to_p0$.

The variance estimator relies on the fact that the residual has mean zero given the assignment. Clustering keeps only the combinations of two pairs with a unit in common. For the other combinations, the mean of the product of the two scores is zero under Assumption~\ref{asm:O3} once the covariates are partialled out. Without the covariates or without Assumption~\ref{asm:O3}, these terms add up to the order of the variance itself, and clustering on units is not consistent.

The matrix $V_n$ in Theorem~\ref{thm:asy} is unknown. The following theorem shows that the limit distribution does not change when $V_n$ is replaced by $\hat V$.
\begin{thm}[Inference]\label{thm:inference}
Let the conditions of Theorem~\ref{thm:asy} hold. Then $\hat V-V_n\to_p0$ and
\[
\hat V^{-1/2}\,\sqrt{N_1}\,(\hat\theta_2-\theta_2)\ \Rightarrow\ N(0,I_2).
\]
\end{thm}

Hence, inference on each coefficient uses the standard error $\sqrt{\hat V_{kk}/N_1}$, and a joint hypothesis on $(\beta,\eta)$ is tested with the Wald statistic.

The results of this section are for a correctly specified formation model, where $\theta_1$ is the true value. Under misspecification, the argument for identification in Section~\ref{sec:recenter} still applies, but we do not derive the asymptotic distribution of the estimator for this case.

\section{Simulations}\label{sec:simulation}

This section studies the finite-sample performance of the estimator of Section~\ref{sec:estimation:procedure} and of the standard errors of Section~\ref{sec:estimation:inference}.

We consider $n\in\{240,960\}$ units in groups of size $m\in\{3,4,8\}$, assigned by uniform design. Each unit has a characteristic $x_i$ that is uniform on $[-1,1]$. We draw the characteristics once for each $n$ and hold them fixed, so every replication is a draw of the assignment and of the shocks given $W$. The covariates are $X_{ij}=(1,d_{ij})'$ with $d_{ij}=|x_i-x_j|$. Each unit has a standard normal node shock $\xi_i$, and each pair has a pair shock $\xi_{ij}$ that is uniform on $[0,1]$. All shocks are independent. The link is $L_{ij}=\ind\{\xi_{ij}\le p^{\xi}_{ij}\}$ with
\[
p^{\xi}_{ij}=\begin{cases}F(0.3-1.5\,d_{ij})\,\rho_i\rho_j&\text{if }Z_{ij}=1,\\ F(\ln 3-\ln n-d_{ij})&\text{if }Z_{ij}=0,\end{cases}
\]
where $\rho_i=1+0.3\,\mathrm{sign}(\xi_i)$. Hence, a unit has fewer than two friends outside its group on average at both values of $n$. Since $\rho_i$ has mean one, the logit of Step~1 is correctly specified, and the dependence ratios are $\kappa=(1,1,1.09)$. The outcome is
\begin{align*}
Y_{ij}&=\beta\,L_{ij}+\eta\,C_{ij}+1+0.8\,d_{ij}+u_{ij},\\
u_{ij}&=0.5\,(\xi_i+\xi_j)+0.7\sqrt{12}\,\big(\xi_{ij}-\tfrac12\big),
\end{align*}
with $(\beta,\eta)=(1,0.5)$. The outcome shock contains the node shocks and the pair shock that determine the links. Therefore, both the link and the number of common friends are endogenous, and the outcome shocks of pairs that share a unit are dependent.

\begin{table}[!tbp]
\centering
\caption{Performance of the estimator and of the standard errors}\label{tab:sim-main}
\small
\begin{tabular}{rrr ccc ccc}
\toprule
 & & & \multicolumn{3}{c}{$\hat\beta$ \ ($\beta=1$)} & \multicolumn{3}{c}{$\hat\eta$ \ ($\eta=0.5$)} \\
\cmidrule(lr){4-6}\cmidrule(lr){7-9}
$n$ & $m$ & $N_1$ & Median & SE & 95\% Coverage & Median & SE & 95\% Coverage \\
\midrule
240 & 3 & 240 & 0.999 & 0.586 & 0.985 & 0.493 & 1.900 & 0.975 \\
240 & 4 & 360 & 1.024 & 0.527 & 0.966 & 0.473 & 0.814 & 0.960 \\
240 & 8 & 840 & 1.015 & 0.375 & 0.959 & 0.494 & 0.189 & 0.954 \\
960 & 3 & 960 & 0.981 & 0.338 & 0.971 & 0.541 & 1.007 & 0.966 \\
960 & 4 & 1440 & 0.997 & 0.281 & 0.961 & 0.504 & 0.414 & 0.959 \\
960 & 8 & 3360 & 0.996 & 0.193 & 0.963 & 0.504 & 0.094 & 0.962 \\
\bottomrule
\end{tabular}

\medskip
\parbox{0.95\textwidth}{\footnotesize The table is based on $1000$ replications. Median is the median of the estimates across replications, and SE is the median of the standard errors of Section~\ref{sec:estimation:inference}. 95\% Coverage is the share of replications in which the interval $\hat\theta_{2,k}\pm1.96$ standard errors contains the true value.}
\end{table}

Table~\ref{tab:sim-main} shows that the medians of $\hat\beta$ and $\hat\eta$ are close to the true values. The coverage of nominal $95$ percent intervals is between $95.4$ and $96.6$ percent for $m=4$ and $m=8$. For $m=3$, it is between $96.6$ and $98.5$ percent, so the intervals are conservative in the smallest groups.

The precision of $\hat\eta$ depends strongly on the group size. At $n=240$, its standard error falls from $1.90$ at $m=3$ to $0.19$ at $m=8$. The reason is that the exposure instrument varies with the $m-2$ other members of the group, and there is only one such member at $m=3$. The precision also improves with $n$ at the rate of Theorem~\ref{thm:consistency}. From $n=240$ to $n=960$, the number of same-group pairs $N_1$ is multiplied by four, so the standard errors should be halved. In the table, they are multiplied by a factor between $0.50$ and $0.58$.

\section{Conclusion}\label{sec:conclusion}
This paper studies the identification and estimation of link effects when units are randomly assigned to groups. An assignment to groups changes the link of a pair together with the other links of its two units. Therefore, same-group status alone does not in general separate the direct effect of the link from the spillover effect. We show that the same assignment provides a second instrument, and that the two effects are identified under a rank condition. The simulations suggest that the spillover effect is estimated much more precisely when groups are larger. Our current results have some limitations. We assume that the exposure mapping is correctly specified and that the two effects are the same for all pairs. We also rule out outcome shocks that are common to the members of a group. Relaxing these assumptions is left for future research.

\newpage
\bibliography{refs}

\newpage
\begin{appendices}

\section{Proofs}\label{app:proofs}

Throughout, all statements hold almost surely in $W$. We use the two expectations $\E$ and $\Epi$ as described after Assumption~\ref{asm:O2}.

\subsection{Proofs for Section~\ref{sec:recenter}}\label{app:proofs:id}

Write $e_{ij}=Y_{ij}-\beta L_{ij}-\eta T_{ij}$ as in Section~\ref{sec:recenter:instruments}.

\begin{proof}[Proof of Lemma~\ref{lem:response}]
(i) By Assumption~\ref{asm:F0}, $L_{ij}=\phi(Z_{ij},W_i,W_j,\nu_{ij})$, and $Z_{ij}$ is a function of $g$. By Assumption~\ref{asm:O2}, $\nu_{ij}\perp g|W$. Hence, for $z\in\{0,1\}$ and $Z_{ij}=z$, we have
\[
\E[L_{ij}\mid g,W]=P\big(\phi(z,W_i,W_j,\nu_{ij})=1\mid W\big)=p_{ij}(z).
\]
Since $Z_{ij}$ is binary, we have $p_{ij}(Z_{ij})=a_{ij}+\gamma_{ij}Z_{ij}$.

(ii) By Definition~\ref{def:T}, $T_{ij}=T_{ij}(\bfL_{-ij},W)$, and by Assumption~\ref{asm:F0} every link $L_{kl}$ in $\bfL_{-ij}$ is a function of $(Z_{kl},W_k,W_l,\nu_{kl})$. Hence $T_{ij}=t_{ij}(\bfZ_{-ij},W,\nu)$ for a measurable function $t_{ij}$. As in (i), Assumption~\ref{asm:O2} implies that,
\[
\bT_{ij}(g,W)=\E\big[t_{ij}(\bfz^\circ,W,\nu)\mid W\big]=:\bar t_{ij}(\bfz^\circ,W)
\]
for $\bfZ_{-ij}=\bfz^\circ$. Hence $\bT_{ij}(g,W)=\bar t_{ij}(\bfZ_{-ij},W)$.
\end{proof}

\begin{proof}[Proof of Proposition~\ref{prop:omit}]
Let $A_{ij}$ be a random variable with $\E[|A_{ij}|]<\infty$. We write shorthand notation $\bZ_{ij}=\bZ_{ij}(W)$. Since $q_{Z,ij}=Z_{ij}-\bZ_{ij}$ and $Z_{ij}$ is binary with $\Epi[Z_{ij}\mid W]=\bZ_{ij}$,
\begin{align}
\E[q_{Z,ij}A_{ij}\mid W]
&=\E[Z_{ij}A_{ij}\mid W]-\bZ_{ij}\,\E[A_{ij}\mid W]\notag\\
&=\bZ_{ij}\,\E[A_{ij}\mid Z_{ij}=1,W]\notag\\
&\quad-\bZ_{ij}\,\Big\{\bZ_{ij}\,\E[A_{ij}\mid Z_{ij}=1,W]+(1-\bZ_{ij})\,\E[A_{ij}\mid Z_{ij}=0,W]\Big\}\notag\\
&=\bZ_{ij}(1-\bZ_{ij})\,\big\{\E[A_{ij}\mid Z_{ij}=1,W]-\E[A_{ij}\mid Z_{ij}=0,W]\big\}\notag\\
&=\Varpi(Z_{ij}\mid W)\,\big\{\E[A_{ij}\mid Z_{ij}=1,W]-\E[A_{ij}\mid Z_{ij}=0,W]\big\}.\label{eq:qZ-moment}
\end{align}
The second equality uses $\E[Z_{ij}A_{ij}\mid W]=\bZ_{ij}\,\E[A_{ij}\mid Z_{ij}=1,W]$ and the law of total expectation for $\E[A_{ij}\mid W]$. The last equality uses $\Varpi(Z_{ij}\mid W)=\bZ_{ij}(1-\bZ_{ij})$.

Now focus on the difference term $\E[A_{ij}\mid Z_{ij}=1,W]-\E[A_{ij}\mid Z_{ij}=0,W]$. With $A_{ij}=L_{ij}$, this is $\gamma_{ij}$ by Lemma~\ref{lem:response}(i). On the other hand, with $A_{ij}=T_{ij}$, iterated expectations give $\E[T_{ij}\mid Z_{ij}=z,W]=\Epi[\bT_{ij}\mid Z_{ij}=z,W]$, so the difference is $\tau_{ij}(W)$ by \eqref{eq:tau}. Hence,
\begin{align*}
    &\E[q_{Z,ij}L_{ij}\mid W]=\Varpi(Z_{ij}\mid W)\,\gamma_{ij},\\
    &\E[q_{Z,ij}T_{ij}\mid W]=\Varpi(Z_{ij}\mid W)\,\tau_{ij}(W).
\end{align*}
Taking expectations over $W$ gives
\begin{align*}
    &\E[q_{Z,ij}L_{ij}]=\E\big[\Varpi(Z_{ij}\mid W)\,\gamma_{ij}\big],\\
    &\E[q_{Z,ij}T_{ij}]=\E\big[\Varpi(Z_{ij}\mid W)\,\tau_{ij}(W)\big],
\end{align*}
and their ratio is the second expression for $\lambda$.

Finally, let $A_{ij}=Y_{ij}$. By the expression \eqref{eq:qZ-moment} and \eqref{eq:pair},
\begin{align*}
\E[q_{Z,ij}Y_{ij}\mid W]
&=\Varpi(Z_{ij}\mid W)\,\big\{\E[Y_{ij}\mid Z_{ij}=1,W]-\E[Y_{ij}\mid Z_{ij}=0,W]\big\}\\
&=\Varpi(Z_{ij}\mid W)\,\big\{\beta\,\gamma_{ij}+\eta\,\tau_{ij}(W)\big\}\\
&=\beta\,\Varpi(Z_{ij}\mid W)\,\gamma_{ij}+\eta\,\Varpi(Z_{ij}\mid W)\,\tau_{ij}(W)\\
&=\beta\,\E[q_{Z,ij}L_{ij}\mid W]+\eta\,\E[q_{Z,ij}T_{ij}\mid W].
\end{align*}
Taking expectations over $W$ gives
\[
\E[q_{Z,ij}Y_{ij}]=\beta\,\E[q_{Z,ij}L_{ij}]+\eta\,\E[q_{Z,ij}T_{ij}].
\]
Since $\E[q_{Z,ij}L_{ij}]\neq0$, dividing both sides by it gives
\[
\beta^{Z}=\frac{\E[q_{Z,ij}Y_{ij}]}{\E[q_{Z,ij}L_{ij}]}
=\beta+\eta\,\frac{\E[q_{Z,ij}T_{ij}]}{\E[q_{Z,ij}L_{ij}]}
=\beta+\eta\,\lambda.
\]
\end{proof}

\begin{proof}[Proof of Lemma~\ref{lem:decomp}]
The expectations below exist by the Cauchy-Schwarz inequality, because $f_{ij}$, $T_{ij}$, $u_{ij}$, and $X_{ij}$ have finite second moments and $L_{ij}$ is binary.

For (i), since $f_{ij}$ is $(g,W)$-measurable, by the definitions \eqref{eq:pbar} and \eqref{eq:Tbar},
\begin{align*}
\E[f_{ij}\,L_{ij}]&=\E\big[f_{ij}\,\E[L_{ij}\mid g,W]\big]=\E[f_{ij}\,p_{ij}(g,W)],\\
\E[f_{ij}\,T_{ij}]&=\E\big[f_{ij}\,\E[T_{ij}\mid g,W]\big]=\E[f_{ij}\,\bT_{ij}(g,W)].
\end{align*}
For (ii),  $\E[f_{ij}u_{ij}]=\E[f_{ij}\,\E(u_{ij}\mid g,W)]$, and $\E(u_{ij}\mid g,W)=\E(u_{ij}\mid W)=\mu_{ij}(W)$ because $u_{ij}$ is a function of $\cU$ and $\cU\perp g\mid W$ by Assumption~\ref{asm:O2}.

For (iii), by \eqref{eq:outcome}, $e_{ij}=X_{ij}'\alpha_Y+u_{ij}$. Since $X_{ij}$ and $\mu_{ij}$ are $W$-measurable, $\E[f_{ij}X_{ij}'\alpha_Y]=\E[X_{ij}'\alpha_Y\,\Epi(f_{ij}\mid W)]=0$ and, by (ii), $\E[f_{ij}u_{ij}]=\E[\mu_{ij}(W)\Epi(f_{ij}\mid W)]=0$, which gives \eqref{eq:design-moment} and completes the proof.
\end{proof}

\begin{proof}[Proof of Theorem~\ref{thm:validE}]
(i) Immediate from the definitions. Both instruments are $(g,W)$-measurable; $q_{L,ij}$ is bounded because $p_{ij}\in[0,1]$, and $q_{T,ij}$ is square-integrable because $\E[\bT_{ij}^2]\le\E[T_{ij}^2]<\infty$ by Jensen's inequality.

(ii) By (i), Lemma~\ref{lem:decomp}(iii) applies to each instrument.

(iii) Multiply $Y_{ij}=\beta L_{ij}+\eta T_{ij}+e_{ij}$ by $q_{ij}$ and take expectations. By (ii), $\E[q_{ij}Y_{ij}]=\E[q_{ij}R_{ij}'](\beta,\eta)'=M(\beta,\eta)'$, which is \eqref{eq:moment-class}. By Lemma~\ref{lem:decomp}(i), $M=\E[q_{ij}\bar R_{ij}']=\E\big[\Epi(q_{ij}\bar R_{ij}'\mid W)\big]$. By the definition of the instruments, $\bar R_{ij}=q_{ij}+\Epi[\bar R_{ij}\mid W]$. The second term is a function of $W$, so it is a constant under the design expectation. Therefore,
\begin{align*}
\Epi\big(q_{ij}\bar R_{ij}'\mid W\big)
&=\Epi\big(q_{ij}q_{ij}'\mid W\big)+\Epi\big(q_{ij}\mid W\big)\,\Epi\big[\bar R_{ij}\mid W\big]'\\
&=\Epi\big(q_{ij}q_{ij}'\mid W\big)\\
&=\Epi\Big(\big\{\bar R_{ij}-\Epi[\bar R_{ij}\mid W]\big\}\big\{\bar R_{ij}-\Epi[\bar R_{ij}\mid W]\big\}'\,\Big|\,W\Big)\\
&=\Varpi\big(\bar R_{ij}\mid W\big)=\Sigma_{ij}(W),
\end{align*}
where the second equality follows that $q_{ij}$ has design mean 0. Note that each $\Sigma_{ij}(W)$ is symmetric and positive semidefinite, and so is its expectation.

(iv) Immediately follows from (iii).
\end{proof}

\subsection{Proofs for Section~\ref{sec:bridge}}\label{app:proofs:bridge}

\begin{proof}[Proof of Proposition~\ref{prop:decomp}]
Fix the pair $(i,j)$ and a third party $k$. By Assumption~\ref{asm:F0}, $L_{ik}L_{jk}=\phi(Z_{ik},W_i,W_k,\nu_{ik})\,\phi(Z_{jk},W_j,W_k,\nu_{jk})$, and by the independence assumption Assumption~\ref{asm:O2} the distribution of $(\nu_{ik},\nu_{jk})$ given $(g,W)$ is its distribution given $W$. Hence, for $Z_{ik}=z,\,Z_{jk}=z'$,
\[
\E[L_{ik}L_{jk}\mid g,W]=P\big(L_{ik}(z)=1,\,L_{jk}(z')=1\mid W\big)=\psi_{ij,k}(z,z'),
\]
which is \eqref{eq:colink}. Since the two same-group indicators are binary,
\begin{align*}
\psi_{ij,k}(Z_{ik},Z_{jk})={}&\psi^{00}_{k}+\big(\psi^{10}_{k}-\psi^{00}_{k}\big)Z_{ik}+\big(\psi^{01}_{k}-\psi^{00}_{k}\big)Z_{jk}\\
&+\big(\psi^{11}_{k}-\psi^{10}_{k}-\psi^{01}_{k}+\psi^{00}_{k}\big)Z_{ik}Z_{jk},
\end{align*}
as is checked at the four values of $(Z_{ik},Z_{jk})$. Summing over $k\ne i,j$, with the weights \eqref{eq:weights}, we have
\[
\bC_{ij}(g,W)=\sum_{k}\psi^{00}_{k}+\sum_{k}\{b_kZ_{ik}+d_kZ_{jk}\}+\sum_{k}h_kZ_{ik}Z_{jk}.
\]
By \eqref{eq:transitivity}, $Z_{ik}Z_{jk}=Z_{ij}Z_{ik}$, so the last sum equals $Z_{ij}\sum_kh_kZ_{ik}$. This completes the proof.
\end{proof}

\begin{proof}[Proof of Proposition~\ref{prop:closed}]
By Lemma~\ref{lem:response}(i), $p_{ij}(g,W)=a_{ij}+\gamma_{ij}Z_{ij}$ with $a_{ij}$ and $\gamma_{ij}$ functions of $W$, so $\Epi[p_{ij}\mid W]=a_{ij}+\gamma_{ij}\bZ_{ij}(W)$ and $q_{L,ij}=\gamma_{ij}\{Z_{ij}-\bZ_{ij}(W)\}$. It immediately follows that under uniform design, $\bZ_{ij}(W)=c_1$.

With $T_{ij}=C_{ij}$, \eqref{eq:Tbar} gives $\bT_{ij}(g,W)=\sum_{k\ne i,j}\E[L_{ik}L_{jk}\mid g,W]=\bC_{ij}(g,W)$. By Proposition~\ref{prop:decomp}, with the weights \eqref{eq:weights},
\[
\bC_{ij}(g,W)=\sum_k\psi^{00}_{k}+\sum_kb_kZ_{ik}+\sum_kd_kZ_{jk}+\sum_kh_kZ_{ij}Z_{ik}.
\]
Under uniform design, $\Epi[Z_{ik}\mid W]=\Epi[Z_{jk}\mid W]=c_1$ and $\Epi[Z_{ij}Z_{ik}\mid W]=c_2$ for distinct $i,j,k$, and the weights and the first sum are functions of $W$. Subtracting the design mean term by term gives the expression and completes the proof.
\end{proof}

\subsection{Proofs for Section~\ref{sec:estimation}}\label{app:proofs:est}

This subsection proves the three theorems of Section~\ref{sec:estimation}. The proofs depend on several calculations in the lemmas located in Appendix~\ref{app:proofs:lemmas}.

\paragraph{Notation.} Throughout this subsection and the next, $C$ and $c$ denote positive constants that depend on $m$, $a_{\max}$, the bound on $X_{ij}$, the constant of Assumption~\ref{asm:R}(ii), and $C_u$, but not on $n$ or on the assignment. Their values can change from one line to the next. The constant $K$ is the constant of Lemma~\ref{lem:fbounds}. We take $a_{\max}\ge1$ without loss of generality, and we take $n\ge a_{\max}$. For every pair, we let
\begin{equation*}
\epsilon_{ij}=
\begin{cases}
1 & \text{if } Z_{ij}=1,\\
a_{\max}/n & \text{if } Z_{ij}=0,
\end{cases}
\end{equation*}
so that $\epsilon_{ij}\le1$. By Assumption~\ref{asm:R}(i) and Lemma~\ref{lem:fbounds}(a),
\begin{align}
p^{\xi}_{ij}&\le\epsilon_{ij},\label{eq:eps-p}\\
\|q_{ij}\|&\le K\epsilon_{ij}.\label{eq:eps-q}
\end{align}
The proofs use three sums of these bounds. For every assignment, every unit $i$, and every pair $(i,j)$,
\begin{align}
\sum_{j\ne i}\epsilon_{ij}&\le C,\label{eq:eps-row}\\
\sum_{k\ne i,j}\epsilon_{ik}\,\epsilon_{jk}&\le C\,\epsilon_{ij},\label{eq:eps-tri}\\
\sum_{i<j}\epsilon_{ij}&\le CN_1.\label{eq:eps-tot}
\end{align}
We verify the three bounds by counting. For \eqref{eq:eps-row}, a unit has $m-1$ partners in its group and $n-m$ partners outside, so that
\begin{equation*}
\sum_{j\ne i}\epsilon_{ij}=(m-1)+(n-m)\,\frac{a_{\max}}{n}\le m-1+a_{\max}.
\end{equation*}
For \eqref{eq:eps-tri}, a same-group pair has $\epsilon_{ij}=1$, $m-2$ third parties in its group, and $n-m$ third parties outside, so that
\begin{equation*}
\sum_{k\ne i,j}\epsilon_{ik}\,\epsilon_{jk}=(m-2)+(n-m)\,\frac{a_{\max}^2}{n^2}\le\big(m-2+a_{\max}^2\big)\,\epsilon_{ij}.
\end{equation*}
A cross-group pair has $\epsilon_{ij}=a_{\max}/n$, $2(m-1)$ third parties in one of the two groups, and $n-2m$ third parties in neither group, so that
\begin{equation*}
\sum_{k\ne i,j}\epsilon_{ik}\,\epsilon_{jk}=2(m-1)\,\frac{a_{\max}}{n}+(n-2m)\,\frac{a_{\max}^2}{n^2}\le\big(2m-2+a_{\max}\big)\,\epsilon_{ij}.
\end{equation*}
For \eqref{eq:eps-tot}, there are $N_1$ same-group pairs and $N-N_1$ cross-group pairs, so that
\begin{equation*}
\sum_{i<j}\epsilon_{ij}=N_1+(N-N_1)\,\frac{a_{\max}}{n}\le N_1+\frac{(n-1)\,a_{\max}}{2}\le(1+a_{\max})\,N_1 .
\end{equation*}
Since $\epsilon_{ij}\le1$, the bound \eqref{eq:eps-tot} also holds for $\sum_{i<j}\epsilon_{ij}^{\,2}$ and for $\sum_{i<j}\epsilon_{ij}^{\,3}$.

We write $\alpha$ and $\beta$ for dyads when two pairs appear in one sum, and we write $\alpha\sim\beta$ when the two dyads have a unit in common, where a dyad is also related to itself. Sums over $\alpha\sim\beta$ are over ordered pairs of dyads. Finally, we write
\begin{equation*}
\Omega^{g}_{S,n}=N_1^{-1}\,\Var(S_n\mid g,W)
\end{equation*}
for the variance of $S_n$ given the assignment, per same-group pair. This matrix is a function of $(g,W)$, and the matrix $\Omega_{S,n}$ of \eqref{eq:Omega-n} is its design mean.

\begin{proof}[Proof of Theorem~\ref{thm:consistency}]
Recall the matrix $\hat K=N_1^{-1}\sum_{i<j}q_{ij}(\hat\theta_1)\,\tilde R_{ij}'$ defined after \eqref{eq:clustervar}. By \eqref{eq:thetahat-error},
\begin{equation*}
\hat\theta_2-\theta_2=\hat K^{-1}\,N_1^{-1}\sum_{i<j}q_{ij}(\hat\theta_1)\,\tilde u_{ij}.
\end{equation*}
The proof has three steps. Step~1 shows that $\hat K$ is close to $K_n$. Step~2 shows that the score is the sum $S_n$ of \eqref{eq:AB} plus terms of smaller order, and that $S_n=O_p(N_1^{1/2})$. Step~3 combines the two results.

\emph{Events.} Let $\mathcal N$ be the ball around $\theta_1$ of Assumption~\ref{asm:R}(ii), and let
\begin{align*}
\mathcal E_{1n}&=\big\{\hat\theta_1\in\mathcal N\big\},\\
\mathcal E_{2n}&=\Big\{\lambda_{\min}\Big(N^{-1}\sum_{k<l}X_{kl}X_{kl}'\Big)\ge c\Big\}.
\end{align*}
The radius of $\mathcal N$ does not depend on $n$, so $P(\mathcal E_{1n})\to1$ by Assumption~\ref{asm:asy}. Moreover, $P(\mathcal E_{2n})\to1$ by Assumption~\ref{asm:R}(iii), and $\mathcal E_{2n}$ is determined by $W$. We derive every bound that involves $\hat\theta_1$ on $\mathcal E_{1n}$, and every bound that involves the inverse of $\sum_{k<l}X_{kl}X_{kl}'$ on $\mathcal E_{2n}$. Both events have probability approaching one, so this restriction does not affect a statement of the form $O_p$ or $o_p$.

\emph{Preliminary bounds.} First, by Lemma~\ref{lem:fbounds}(c), the instruments and their first two derivatives are at most $C\epsilon_{ij}$ in norm, uniformly over $\mathcal N$. With \eqref{eq:eps-tot}, this gives, for $r\in\{0,1,2\}$,
\begin{equation}\label{eq:sup-sums}
\sum_{i<j}\sup_{\tilde\theta_1\in\mathcal N}\big\|\partial^{r}_{\tilde\theta_1}q_{ij}(\tilde\theta_1)\big\|\le C\sum_{i<j}\epsilon_{ij}\le CN_1 .
\end{equation}
Second, on $\mathcal E_{1n}$, the mean value theorem gives, for every pair,
\begin{equation}\label{eq:q-mvt}
\big\|q_{ij}(\hat\theta_1)-q_{ij}\big\|\le\|\hat\theta_1-\theta_1\|\,\sup_{\tilde\theta_1\in\mathcal N}\big\|\partial_{\tilde\theta_1}q_{ij}(\tilde\theta_1)\big\| .
\end{equation}
Third, by \eqref{eq:eps-p} and \eqref{eq:eps-tri},
\begin{align}
\E\big[\|R_{ij}\|\mid g,W\big]&\le p_{ij}(g,W)+\bC_{ij}(g,W)\notag\\
&\le\epsilon_{ij}+\sum_{k\ne i,j}\epsilon_{ik}\,\epsilon_{jk}\notag\\
&\le C\epsilon_{ij}.\label{eq:R-mean}
\end{align}

\emph{Step 1. The matrix.} Let $\hat\Pi=\big(\sum_{k<l}R_{kl}X_{kl}'\big)\big(\sum_{k<l}X_{kl}X_{kl}'\big)^{-1}$ be the matrix of the coefficients of the regressions of the two regressors on the covariates, so that $\tilde R_{ij}=R_{ij}-\hat\Pi X_{ij}$. Let $\bar R_{ij}=\E[R_{ij}\mid g,W]$. We substitute $\tilde R_{ij}$ and then add and subtract $q_{ij}R_{ij}'$ and $q_{ij}\bar R_{ij}'$. This gives four parts,
\begin{align}
N_1\hat K
&=\sum_{i<j}q_{ij}(\hat\theta_1)\,R_{ij}'-\Big(\sum_{i<j}q_{ij}(\hat\theta_1)X_{ij}'\Big)\hat\Pi'\notag\\
&=\underbrace{\sum_{i<j}q_{ij}\bar R_{ij}'}_{\text{(a)}}
+\underbrace{\sum_{i<j}q_{ij}\,(R_{ij}-\bar R_{ij})'}_{\text{(b)}}\notag\\
&\quad+\underbrace{\sum_{i<j}\{q_{ij}(\hat\theta_1)-q_{ij}\}R_{ij}'}_{\text{(c)}}
-\underbrace{\Big(\sum_{i<j}q_{ij}(\hat\theta_1)X_{ij}'\Big)\hat\Pi'}_{\text{(d)}}.\label{eq:K-parts}
\end{align}
Parts (a) and (b) add up to the matrix at the true formation parameter and without the adjustment for the covariates. Part (c) comes from estimating the formation parameter, and part (d) comes from partialling out the covariates. We treat the four parts in turn.

\emph{Part (a).} This part is a function of $(g,W)$. We compute its design mean, and we then use Lemma~\ref{prop:designLLN} to show that part (a) is close to this mean. By Definition~\ref{def:instruments}, $q_{ij}=\bar R_{ij}-\Epi[\bar R_{ij}\mid W]$, and $\Epi[q_{ij}\mid W]=0$. Hence,
\begin{align*}
\Epi\big[q_{ij}\bar R_{ij}'\mid W\big]
&=\Epi\big[q_{ij}q_{ij}'\mid W\big]+\Epi\big[q_{ij}\mid W\big]\,\Epi\big[\bar R_{ij}\mid W\big]'\\
&=\Sigma_{ij}(W).
\end{align*}
Summing over the pairs and using \eqref{eq:Kn} gives the design mean,
\begin{equation*}
\Epi\Big[\sum_{i<j}q_{ij}\bar R_{ij}'\,\Big|\,W\Big]=\sum_{i<j}\Sigma_{ij}(W)=N_1K_n .
\end{equation*}
Part (a) is a $2\times2$ matrix. By Lemma~\ref{prop:designLLN}, each of its four entries differs from its design mean by $O_p(N_1^{1/2})$. Therefore,
\begin{equation*}
\text{(a)}=N_1K_n+O_p\big(N_1^{1/2}\big).
\end{equation*}

\emph{Part (b).} The instrument $q_{ij}$ is a function of $(g,W)$, so this part has mean zero given $(g,W)$,
\begin{equation*}
\E\Big[\sum_{i<j}q_{ij}\,(R_{ij}-\bar R_{ij})'\,\Big|\,g,W\Big]=\sum_{i<j}q_{ij}\,\big(\E[R_{ij}\mid g,W]-\bar R_{ij}\big)'=0 .
\end{equation*}
Part (a) is a function of $(g,W)$. Therefore, given $(g,W)$, the variance of every entry of part (b) is the variance of the same entry of $\sum_{i<j}q_{ij}R_{ij}'$, and this variance is at most $CN_1$ by Lemma~\ref{lem:matrix-var}. By Chebyshev's inequality,
\begin{equation*}
\text{(b)}=O_p\big(N_1^{1/2}\big).
\end{equation*}

\emph{Part (c).} On $\mathcal E_{1n}$, \eqref{eq:q-mvt} gives
\begin{equation*}
\|\text{(c)}\|\le\sum_{i<j}\big\|q_{ij}(\hat\theta_1)-q_{ij}\big\|\,\|R_{ij}\|
\le\|\hat\theta_1-\theta_1\|\sum_{i<j}\sup_{\tilde\theta_1\in\mathcal N}\big\|\partial_{\tilde\theta_1}q_{ij}(\tilde\theta_1)\big\|\,\|R_{ij}\| .
\end{equation*}
The supremum is a function of $(g,W)$, and it is at most $C\epsilon_{ij}$. Therefore, by \eqref{eq:R-mean} and \eqref{eq:eps-tot},
\begin{equation*}
\E\Big[\sum_{i<j}\sup_{\tilde\theta_1\in\mathcal N}\big\|\partial_{\tilde\theta_1}q_{ij}(\tilde\theta_1)\big\|\,\|R_{ij}\|\ \Big|\ g,W\Big]\le C\sum_{i<j}\epsilon_{ij}^{\,2}\le CN_1 .
\end{equation*}
By Markov's inequality, the sum is $O_p(N_1)$. Hence, by Assumption~\ref{asm:asy},
\begin{equation*}
\text{(c)}=o_p\big(N_1^{-1/4}\big)\,O_p(N_1)=o_p(N_1).
\end{equation*}

\emph{Part (d).} We bound the two factors of this part separately. For the first factor, $X_{kl}$ is bounded, so \eqref{eq:R-mean} and \eqref{eq:eps-tot} give
\begin{equation*}
\E\Big[\Big\|\sum_{k<l}R_{kl}X_{kl}'\Big\|\ \Big|\ g,W\Big]\le C\sum_{k<l}\epsilon_{kl}\le CN_1\le Cn .
\end{equation*}
By Markov's inequality, $\sum_{k<l}R_{kl}X_{kl}'=O_p(n)$. On $\mathcal E_{2n}$, $\big\|\big(\sum_{k<l}X_{kl}X_{kl}'\big)^{-1}\big\|\le(cN)^{-1}$, and $N=n(n-1)/2$. Therefore,
\begin{equation}\label{eq:Pihat-rate}
\hat\Pi=O_p(n)\,O\big(N^{-1}\big)=O_p\big(n^{-1}\big).
\end{equation}
For the second factor, on $\mathcal E_{1n}$, \eqref{eq:sup-sums} with $r=0$ gives
\begin{equation*}
\Big\|\sum_{i<j}q_{ij}(\hat\theta_1)X_{ij}'\Big\|\le C\sum_{i<j}\big\|q_{ij}(\hat\theta_1)\big\|\le CN_1 .
\end{equation*}
Hence,
\begin{equation*}
\text{(d)}=O(N_1)\,O_p\big(n^{-1}\big)=O_p(1).
\end{equation*}

In summary, dividing \eqref{eq:K-parts} by $N_1$ and using the bounds on the four parts gives
\begin{align*}
\hat K-K_n
&=N_1^{-1}\big\{\text{(a)}-N_1K_n\big\}+N_1^{-1}\,\text{(b)}+N_1^{-1}\,\text{(c)}-N_1^{-1}\,\text{(d)}\\
&=O_p\big(N_1^{-1/2}\big)+O_p\big(N_1^{-1/2}\big)+o_p(1)+O_p\big(N_1^{-1}\big)\\
&=o_p(1).
\end{align*}
We now bound the inverses. The matrix $K_n=N_1^{-1}\sum_{i<j}\Epi[q_{ij}q_{ij}'\mid W]$ is symmetric and positive semidefinite, and by Lemma~\ref{lem:fbounds}(a),
\begin{equation*}
\|K_n\|\le\mathrm{tr}(K_n)=N_1^{-1}\,\Epi\Big[\sum_{i<j}\|q_{ij}\|^2\,\Big|\,W\Big]\le2K^2 .
\end{equation*}
With probability approaching one, $\lambda_{\min}(K_n)\ge c$ and $\|\hat K-K_n\|\le c/2$. On this event, for every $x\in\mathbb R^2$,
\begin{equation*}
\|\hat Kx\|\ge\|K_nx\|-\|(\hat K-K_n)x\|\ge\frac c2\,\|x\| .
\end{equation*}
Therefore, $\hat K$ is invertible on this event, and
\begin{align}
\|K_n^{-1}\|&\le c^{-1},\notag\\
\|\hat K^{-1}\|&\le2c^{-1},\notag\\
\hat K^{-1}-K_n^{-1}&=\hat K^{-1}\,(K_n-\hat K)\,K_n^{-1}=o_p(1).\label{eq:Kinv}
\end{align}

\emph{Step 2. The score.} Recall that $\tilde u_{ij}=u_{ij}-X_{ij}'\hat c$. On $\mathcal E_{1n}$, a second-order expansion gives, for every pair,
\begin{align}
q_{ij}(\hat\theta_1)&=q_{ij}+\partial_{\theta_1}q_{ij}\,(\hat\theta_1-\theta_1)+\varrho_{ij},\label{eq:q-expand}\\
\|\varrho_{ij}\|&\le\|\hat\theta_1-\theta_1\|^2\,\sup_{\tilde\theta_1\in\mathcal N}\big\|\partial^2_{\tilde\theta_1}q_{ij}(\tilde\theta_1)\big\| .\label{eq:rho-bound}
\end{align}
We substitute the residual and then the expansion in the score. This gives four terms,
\begin{align}
\sum_{i<j}q_{ij}(\hat\theta_1)\,\tilde u_{ij}
&=\sum_{i<j}q_{ij}(\hat\theta_1)\,u_{ij}-\Big(\sum_{i<j}q_{ij}(\hat\theta_1)X_{ij}'\Big)\hat c\notag\\
&=\underbrace{S_n}_{\text{(I)}}
+\underbrace{\Big\{\sum_{i<j}u_{ij}\,\partial_{\theta_1}q_{ij}\Big\}(\hat\theta_1-\theta_1)}_{\text{(II)}}\notag\\
&\quad+\underbrace{\sum_{i<j}\varrho_{ij}\,u_{ij}}_{\text{(III)}}
-\underbrace{\Big(\sum_{i<j}q_{ij}(\hat\theta_1)X_{ij}'\Big)\hat c}_{\text{(IV)}}.\label{eq:score-four}
\end{align}
Term (I) is the sum $S_n=\sum_{i<j}q_{ij}u_{ij}$ of \eqref{eq:AB}, which is the score at the true formation parameter and without the adjustment for the covariates. Term (II) is the first-order effect of estimating the formation parameter. Term (III) is the second-order remainder of the expansion. Term (IV) comes from partialling out the covariates. We treat the four terms in turn.

\emph{Term (I).} By Assumption~\ref{asm:S}, the shock $u_{ij}$ is a function of $W$ and of shocks that are independent of $g$ given $W$. Moreover, $\E[u_{ij}\mid W]=0$ by Assumption~\ref{asm:O3}. Hence,
\begin{equation}\label{eq:u-mean}
\E[u_{ij}\mid g,W]=\E[u_{ij}\mid W]=0 .
\end{equation}
The instrument $q_{ij}$ is a function of $(g,W)$. Therefore,
\begin{align*}
\E[S_n\mid g,W]&=\sum_{i<j}q_{ij}\,\E[u_{ij}\mid g,W]=0,\\
\big\|\Var(S_n\mid g,W)\big\|&\le CN_1,
\end{align*}
where the second line is Lemma~\ref{prop:cltS}(i). By Chebyshev's inequality,
\begin{equation*}
\text{(I)}=S_n=O_p\big(N_1^{1/2}\big).
\end{equation*}

\emph{Term (II).} Let $D_n=\sum_{i<j}u_{ij}\,\partial_{\theta_1}q_{ij}$. The formation parameter enters $q_{ij}(\tilde\theta_1)$ only through the link response and the weights, which are functions of $W$ (Proposition~\ref{prop:closed}). Therefore, the derivative $\partial_{\theta_1}q_{ij}$ is a function of $(g,W)$, and \eqref{eq:u-mean} gives
\begin{equation*}
\E[D_n\mid g,W]=\sum_{i<j}\partial_{\theta_1}q_{ij}\,\E[u_{ij}\mid g,W]=0 .
\end{equation*}
Every column of $D_n$ is a sum of the form of $S_n$, with a column of $\partial_{\theta_1}q_{ij}$ in place of $q_{ij}$. The proof of the variance bound in Lemma~\ref{prop:cltS}(i) uses only two properties of $q_{ij}$. It is a function of $(g,W)$, and it satisfies the bounds of Lemma~\ref{lem:fbounds}(a). The derivative $\partial_{\theta_1}q_{ij}$ is also a function of $(g,W)$, and it satisfies the same bounds with a different constant by Lemma~\ref{lem:fbounds}(c). Therefore, the variance bound applies to every column, and
\begin{equation*}
\big\|\Var(D_n\mid g,W)\big\|\le CN_1 .
\end{equation*}
By Chebyshev's inequality, $D_n=O_p(N_1^{1/2})$. Hence, by Assumption~\ref{asm:asy},
\begin{equation*}
\text{(II)}=D_n\,(\hat\theta_1-\theta_1)=O_p\big(N_1^{1/2}\big)\,o_p\big(N_1^{-1/4}\big)=o_p\big(N_1^{1/2}\big).
\end{equation*}
This bound does not use an influence function of $\hat\theta_1$.

\emph{Term (III).} By \eqref{eq:rho-bound},
\begin{equation*}
\|\text{(III)}\|\le\sum_{i<j}\|\varrho_{ij}\|\,|u_{ij}|
\le\|\hat\theta_1-\theta_1\|^2\sum_{i<j}\sup_{\tilde\theta_1\in\mathcal N}\big\|\partial^2_{\tilde\theta_1}q_{ij}(\tilde\theta_1)\big\|\,|u_{ij}| .
\end{equation*}
We have $\E[|u_{ij}|\mid g,W]\le C_u^{1/4}$ by Assumption~\ref{asm:S}(iii). Therefore, by \eqref{eq:sup-sums} with $r=2$,
\begin{equation*}
\E\Big[\sum_{i<j}\sup_{\tilde\theta_1\in\mathcal N}\big\|\partial^2_{\tilde\theta_1}q_{ij}(\tilde\theta_1)\big\|\,|u_{ij}|\ \Big|\ g,W\Big]\le CN_1 .
\end{equation*}
By Markov's inequality, the sum is $O_p(N_1)$. Hence, by Assumption~\ref{asm:asy},
\begin{equation*}
\text{(III)}=o_p\big(N_1^{-1/2}\big)\,O_p(N_1)=o_p\big(N_1^{1/2}\big).
\end{equation*}
This is the step that requires the rate $N_1^{-1/4}$.

\emph{Term (IV).} We bound the two factors of this term separately. For the factor $\hat c$, Assumptions~\ref{asm:O3} and~\ref{asm:S} give $\E[u_\alpha u_\beta\mid W]=0$ for two dyads with no unit in common, and $|\E[u_\alpha u_\beta\mid W]|\le C_u^{1/2}$ otherwise. A dyad has a unit in common with fewer than $2n$ dyads, and $X$ is bounded. Therefore,
\begin{align*}
\E\Big[\Big\|\sum_\alpha X_\alpha u_\alpha\Big\|^2\ \Big|\ W\Big]
&=\sum_{\alpha\sim\beta}X_\alpha'X_\beta\,\E[u_\alpha u_\beta\mid W]\\
&\le C\,\#\{(\alpha,\beta):\alpha\sim\beta\}\\
&\le CNn .
\end{align*}
On $\mathcal E_{2n}$, $\|\hat c\|\le(cN)^{-1}\,\|\sum_\alpha X_\alpha u_\alpha\|$. The event $\mathcal E_{2n}$ is determined by $W$, and $N\ge n^2/4$. Hence, on $\mathcal E_{2n}$,
\begin{equation*}
\E\big[\|\hat c\|^2\mid W\big]\le(cN)^{-2}\,CNn\le\frac Cn ,
\end{equation*}
and, by Markov's inequality,
\begin{equation}\label{eq:chat-rate}
\hat c=O_p\big(n^{-1/2}\big).
\end{equation}
For the factor that multiplies $\hat c$, we separate the value at the true formation parameter,
\begin{equation*}
\sum_{i<j}q_{ij}(\hat\theta_1)X_{ij}'=\sum_{i<j}q_{ij}X_{ij}'+\sum_{i<j}\{q_{ij}(\hat\theta_1)-q_{ij}\}X_{ij}' .
\end{equation*}
The first sum is $O_p(N_1^{1/2})$ by Lemma~\ref{prop:designLLN}. For the second sum, we use \eqref{eq:q-mvt}, \eqref{eq:sup-sums} with $r=1$, and Assumption~\ref{asm:asy}. This gives
\begin{align*}
\sum_{i<j}q_{ij}X_{ij}'&=O_p\big(N_1^{1/2}\big),\\
\Big\|\sum_{i<j}\{q_{ij}(\hat\theta_1)-q_{ij}\}X_{ij}'\Big\|
&\le C\,\|\hat\theta_1-\theta_1\|\sum_{i<j}\sup_{\tilde\theta_1\in\mathcal N}\big\|\partial_{\tilde\theta_1}q_{ij}(\tilde\theta_1)\big\|
=o_p\big(N_1^{3/4}\big).
\end{align*}
Therefore,
\begin{equation}\label{eq:qX-rate}
\sum_{i<j}q_{ij}(\hat\theta_1)X_{ij}'=o_p\big(N_1^{3/4}\big).
\end{equation}
Since $n=2N_1/(m-1)$, \eqref{eq:chat-rate} gives $\hat c=O_p(N_1^{-1/2})$. Hence,
\begin{equation*}
\text{(IV)}=o_p\big(N_1^{3/4}\big)\,O_p\big(N_1^{-1/2}\big)=o_p\big(N_1^{1/4}\big)=o_p\big(N_1^{1/2}\big).
\end{equation*}

In summary, term (I) is $S_n=O_p(N_1^{1/2})$, and terms (II), (III), and (IV) are $o_p(N_1^{1/2})$. Therefore, dividing \eqref{eq:score-four} by $N_1^{1/2}$ gives
\begin{equation}\label{eq:score-expansion}
N_1^{-1/2}\sum_{i<j}q_{ij}(\hat\theta_1)\,\tilde u_{ij}=N_1^{-1/2}S_n+o_p(1),
\end{equation}
where $N_1^{-1/2}S_n=O_p(1)$.

\emph{Step 3. The estimator.} By \eqref{eq:thetahat-error}, \eqref{eq:score-expansion}, and \eqref{eq:Kinv},
\begin{align}
\sqrt{N_1}\,(\hat\theta_2-\theta_2)
&=\hat K^{-1}\,N_1^{-1/2}\sum_{i<j}q_{ij}(\hat\theta_1)\,\tilde u_{ij}\notag\\
&=\hat K^{-1}\,\big\{N_1^{-1/2}S_n+o_p(1)\big\}\notag\\
&=K_n^{-1}\,N_1^{-1/2}S_n+\big(\hat K^{-1}-K_n^{-1}\big)\,N_1^{-1/2}S_n+o_p(1)\notag\\
&=K_n^{-1}\,N_1^{-1/2}S_n+o_p(1).\label{eq:est-expansion}
\end{align}
The third line uses $\|\hat K^{-1}\|\le2c^{-1}$, and the last line uses $N_1^{-1/2}S_n=O_p(1)$. Since $\|K_n^{-1}\|\le c^{-1}$ with probability approaching one, the right-hand side is $O_p(1)$. Hence, $\hat\theta_2-\theta_2=O_p(N_1^{-1/2})$.
\end{proof}

\begin{rmk}[Estimator without partialling out]\label{rmk:nopartial}\normalfont
Consistency does not rely on partialling out the covariates. Let
\begin{equation*}
\check\theta_2=\Big(\sum_{i<j}q_{ij}(\hat\theta_1)\,R_{ij}'\Big)^{-1}\sum_{i<j}q_{ij}(\hat\theta_1)\,Y_{ij}
\end{equation*}
be the estimator that uses $Y_{ij}$ and $R_{ij}$ in place of their residuals. Under the conditions of Theorem~\ref{thm:consistency}, $\check\theta_2-\theta_2\to_p0$. Indeed, $Y_{ij}=R_{ij}'\theta_2+X_{ij}'\alpha_Y+u_{ij}$ by \eqref{eq:outcome}. With $\check K=N_1^{-1}\sum_{i<j}q_{ij}(\hat\theta_1)\,R_{ij}'$, this gives
\begin{equation*}
\check\theta_2-\theta_2=\check K^{-1}\,N_1^{-1}\Big\{\sum_{i<j}q_{ij}(\hat\theta_1)\,u_{ij}+\Big(\sum_{i<j}q_{ij}(\hat\theta_1)X_{ij}'\Big)\alpha_Y\Big\}.
\end{equation*}
We bound the three factors with the proof of Theorem~\ref{thm:consistency}. The matrix $N_1\check K$ is the sum of parts (a), (b), and (c) of \eqref{eq:K-parts}, so that $\check K-K_n=o_p(1)$ by Step~1 of that proof and $\|\check K^{-1}\|\le2c^{-1}$ with probability approaching one. The first sum in the braces is the sum of terms (I), (II), and (III) of \eqref{eq:score-four}, and the second sum is bounded in \eqref{eq:qX-rate}. Hence,
\begin{align*}
\sum_{i<j}q_{ij}(\hat\theta_1)\,u_{ij}&=O_p\big(N_1^{1/2}\big),\\
\Big(\sum_{i<j}q_{ij}(\hat\theta_1)X_{ij}'\Big)\alpha_Y&=o_p\big(N_1^{3/4}\big),\\
\check\theta_2-\theta_2&=O_p(1)\,N_1^{-1}\,o_p\big(N_1^{3/4}\big)=o_p\big(N_1^{-1/4}\big).
\end{align*}

The second sum is absent from the score of $\hat\theta_2$. At the true formation parameter, it is $\sum_{i<j}q_{ij}X_{ij}'\alpha_Y$, which is a function of $(g,W)$ with design mean zero. The score $S_n$ has mean zero given $(g,W)$, so the two are uncorrelated given $W$, and the variance of their sum is the sum of the two variances. This is the reason for partialling out the covariates.
\end{rmk}

\begin{proof}[Proof of Theorem~\ref{thm:asy}]
By \eqref{eq:est-expansion},
\begin{equation*}
\sqrt{N_1}\,(\hat\theta_2-\theta_2)=K_n^{-1}\,N_1^{-1/2}S_n+o_p(1).
\end{equation*}
It remains to derive the limit distribution of $S_n$. Step~1 shows that, given $W$, $N_1^{-1/2}S_n$ is approximately normal with variance $\Omega_{S,n}$. Step~2 standardizes the estimator by $V_n$ and derives its limit distribution.

\emph{Step 1. The characteristic function of $S_n$ given $W$.} For $\tau\in\mathbb R^2$, we write
\begin{align*}
\Psi^{g}_n(\tau;W)&=\E\big[\exp\big(\mathrm i\,N_1^{-1/2}\tau'S_n\big)\,\big|\,g,W\big],\\
\Psi_n(\tau;W)&=\E\big[\exp\big(\mathrm i\,N_1^{-1/2}\tau'S_n\big)\,\big|\,W\big]=\Epi\big[\Psi^{g}_n(\tau;W)\mid W\big].
\end{align*}
The matrix $\Omega^{g}_{S,n}$ is random, and neither it nor its design mean $\Omega_{S,n}$ is assumed to converge. Therefore, we cannot combine a central limit theorem given the assignment with a law of large numbers over the assignment by Slutsky's lemma, and we work with characteristic functions. We fix $B<\infty$, and we show that
\begin{equation}\label{eq:cf}
\sup_{\|\tau\|\le B}\Big|\Psi_n(\tau;W)-\exp\big(-\tfrac12\,\tau'\Omega_{S,n}\tau\big)\Big|\to0\quad\text{uniformly in }W.
\end{equation}
The argument uses two results. First, by Lemma~\ref{prop:cltS}(ii),
\begin{equation*}
r_n(B):=\sup_{\|\tau\|\le B}\ \sup_{g\in\cG(m)}\Big|\Psi^{g}_n(\tau;W)-\exp\big(-\tfrac12\,\tau'\Omega^{g}_{S,n}\tau\big)\Big|\to0\quad\text{uniformly in }W.
\end{equation*}
Second, by Lemma~\ref{prop:designLLN}, every entry of $N_1\Omega^{g}_{S,n}=\Var(S_n\mid g,W)$ has design variance at most $Cn$. The norm of a $2\times2$ matrix is at most the sum of the absolute values of its four entries. Hence, by Jensen's inequality,
\begin{align*}
\Epi\big[\|\Omega^{g}_{S,n}-\Omega_{S,n}\|\mid W\big]
&\le\sum_{a,b=1}^{2}\Epi\big[\big|(\Omega^{g}_{S,n}-\Omega_{S,n})_{ab}\big|\,\big|\,W\big]\\
&\le\sum_{a,b=1}^{2}\Varpi\big((\Omega^{g}_{S,n})_{ab}\mid W\big)^{1/2}\\
&\le4\,N_1^{-1}\,(Cn)^{1/2}\\
&\le CN_1^{-1/2}.
\end{align*}
We combine the two results. For $\|\tau\|\le B$,
\begin{align*}
\Big|\Psi_n(\tau;W)-\exp\big(-\tfrac12\,\tau'\Omega_{S,n}\tau\big)\Big|
&\le\Epi\Big[\Big|\Psi^{g}_n(\tau;W)-\exp\big(-\tfrac12\,\tau'\Omega^{g}_{S,n}\tau\big)\Big|\ \Big|\ W\Big]\\
&\quad+\Epi\Big[\Big|\exp\big(-\tfrac12\,\tau'\Omega^{g}_{S,n}\tau\big)-\exp\big(-\tfrac12\,\tau'\Omega_{S,n}\tau\big)\Big|\ \Big|\ W\Big]\\
&\le r_n(B)+\tfrac12\,B^2\,\Epi\big[\|\Omega^{g}_{S,n}-\Omega_{S,n}\|\mid W\big]\\
&\le r_n(B)+CB^2N_1^{-1/2}.
\end{align*}
The second inequality uses $|e^{-a}-e^{-b}|\le|a-b|$ for $a,b\ge0$, which applies because both matrices are positive semidefinite. The right-hand side does not depend on $\tau$, and it tends to zero uniformly in $W$. This proves \eqref{eq:cf}.

\emph{Step 2. The estimator.} Let $\mathcal A_n$ be the event that $\lambda_{\min}(K_n)\ge c$ and $\lambda_{\min}(\Omega_{S,n})\ge c$. This event is determined by $W$, and $P(\mathcal A_n)\to1$. By Step~1 of the proof of Theorem~\ref{thm:consistency} and by Lemma~\ref{prop:cltS}(i),
\begin{align*}
\|K_n\|&\le C,\\
\|\Omega_{S,n}\|&\le C.
\end{align*}
Therefore, on $\mathcal A_n$, the matrix $V_n=K_n^{-1}\Omega_{S,n}K_n^{-1}$ satisfies
\begin{align*}
\lambda_{\min}(V_n)&\ge\frac{\lambda_{\min}(\Omega_{S,n})}{\|K_n\|^2}\ge\frac{c}{C^2},\\
\lambda_{\max}(V_n)&\le\frac{\|\Omega_{S,n}\|}{\lambda_{\min}(K_n)^2}\le\frac{C}{c^2},
\end{align*}
so that $V_n^{-1/2}$ is bounded. Multiplying \eqref{eq:est-expansion} by $V_n^{-1/2}$ gives the equality in the theorem,
\begin{equation*}
V_n^{-1/2}\,\sqrt{N_1}\,(\hat\theta_2-\theta_2)=V_n^{-1/2}\,K_n^{-1}\,N_1^{-1/2}\,S_n+o_p(1).
\end{equation*}

For the limit, we fix $t\in\mathbb R^2$, and we let $\tau_n=K_n^{-1}V_n^{-1/2}t$ on $\mathcal A_n$ and $\tau_n=0$ otherwise. Then $\tau_n$ is a function of $W$, and on $\mathcal A_n$
\begin{align*}
\|\tau_n\|&\le\|K_n^{-1}\|\,\|V_n^{-1/2}\|\,\|t\|\le C\|t\|,\\
\tau_n'\,\Omega_{S,n}\,\tau_n&=t'V_n^{-1/2}\,K_n^{-1}\Omega_{S,n}K_n^{-1}\,V_n^{-1/2}t=t'V_n^{-1/2}\,V_n\,V_n^{-1/2}t=\|t\|^2,\\
t'V_n^{-1/2}K_n^{-1}N_1^{-1/2}S_n&=N_1^{-1/2}\,\tau_n'S_n .
\end{align*}
Since $\tau_n$ and $\mathcal A_n$ are determined by $W$, the third line gives
\begin{equation*}
\E\Big[\ind_{\mathcal A_n}\exp\big(\mathrm i\,t'V_n^{-1/2}K_n^{-1}N_1^{-1/2}S_n\big)\Big]=\E\big[\ind_{\mathcal A_n}\Psi_n(\tau_n;W)\big].
\end{equation*}
By the first two lines and \eqref{eq:cf} with $B=C\|t\|$,
\begin{align*}
\Big|\E\big[\ind_{\mathcal A_n}\Psi_n(\tau_n;W)\big]-P(\mathcal A_n)\,e^{-\|t\|^2/2}\Big|
&\le\E\Big[\ind_{\mathcal A_n}\Big|\Psi_n(\tau_n;W)-\exp\big(-\tfrac12\,\tau_n'\Omega_{S,n}\tau_n\big)\Big|\Big]\\
&\le\sup_{W}\ \sup_{\|\tau\|\le C\|t\|}\Big|\Psi_n(\tau;W)-\exp\big(-\tfrac12\,\tau'\Omega_{S,n}\tau\big)\Big|\\
&\to0 .
\end{align*}
Since $P(\mathcal A_n)\to1$, the characteristic function of $V_n^{-1/2}K_n^{-1}N_1^{-1/2}S_n$ at $t$ tends to $e^{-\|t\|^2/2}$, which is the characteristic function of the standard normal distribution. Hence,
\begin{equation*}
V_n^{-1/2}\,K_n^{-1}\,N_1^{-1/2}\,S_n\ \Rightarrow\ N(0,I_2),
\end{equation*}
which is the limit in the theorem.
\end{proof}

\begin{proof}[Proof of Theorem~\ref{thm:inference}]
Let $\Omega^{\circ}_n$ be the matrix $\hat\Omega$ of \eqref{eq:clustervar} with the scores $s_{ij}=q_{ij}\,u_{ij}$ in place of $\hat s_{ij}$. The proof has three steps. Step~1 shows that $\Omega^{\circ}_n$ is close to $\Omega_{S,n}$. Step~2 shows that $\hat\Omega$ is close to $\Omega^{\circ}_n$. Step~3 derives the limit of the statistic.

This proof uses sums over two pairs of units. To shorten the notation, we write $\alpha=\{i,j\}$ and $\beta=\{k,l\}$ for dyads, and we write $u_\alpha$, $q_\alpha$, and $\epsilon_\alpha$ for $u_{ij}$, $q_{ij}$, and $\epsilon_{ij}$. As in the notation above, $\alpha\sim\beta$ means that the two dyads have a unit in common, which includes $\alpha=\beta$, and a sum over $\alpha\sim\beta$ is over ordered pairs of dyads. A dyad $\beta$ with $\beta\sim\alpha$ contains one of the two units of $\alpha$. Therefore, by \eqref{eq:eps-row} and \eqref{eq:eps-tot},
\begin{align}
\sum_{\beta\sim\alpha}\epsilon_\beta&\le C,\label{eq:cluster-row}\\
\sum_{\alpha\sim\beta}\epsilon_\alpha\,\epsilon_\beta&\le C\sum_\alpha\epsilon_\alpha\le CN_1 .\label{eq:cluster-count}
\end{align}

\emph{Step 1. The variance estimator with the scores $s_{ij}$.} We first write $\Omega^{\circ}_n$ as a sum over dyads. Let $s_i=\sum_{j\ne i}s_{ij}$. The sum $\sum_is_is_i'$ contains $s_\alpha s_\beta'$ once for each ordered pair of distinct dyads with a unit in common, and it contains $s_\alpha s_\alpha'$ twice. Therefore,
\begin{align*}
N_1\Omega^{\circ}_n
&=\sum_{i=1}^{n}s_is_i'-\sum_{\alpha}s_\alpha s_\alpha'\\
&=\sum_{\alpha\sim\beta}s_\alpha s_\beta'\\
&=\sum_{\alpha\sim\beta}q_\alpha q_\beta'\,u_\alpha u_\beta .
\end{align*}
We then compute the mean given $(g,W)$. By Assumption~\ref{asm:S}, the shocks are independent of $g$ given $W$, so that $\E[u_\alpha u_\beta\mid g,W]=\E[u_\alpha u_\beta\mid W]$. If $\alpha$ and $\beta$ have no unit in common, then $u_\alpha$ and $u_\beta$ are independent given $W$, and they have mean zero by Assumption~\ref{asm:O3}. Therefore, $\E[u_\alpha u_\beta\mid W]=0$ unless $\alpha\sim\beta$. Hence,
\begin{align*}
\E\big[N_1\Omega^{\circ}_n\mid g,W\big]
&=\sum_{\alpha\sim\beta}q_\alpha q_\beta'\,\E[u_\alpha u_\beta\mid W]\\
&=\sum_{\alpha}\sum_{\beta}q_\alpha q_\beta'\,\E[u_\alpha u_\beta\mid W]\\
&=\Var(S_n\mid g,W),
\end{align*}
so that $\E[\Omega^{\circ}_n\mid g,W]=\Omega^{g}_{S,n}$.

We now bound the variance of $\Omega^{\circ}_n$ given $(g,W)$. We fix $t\in\mathbb R^2$ and let $\phi_\alpha=t'q_\alpha$, so that $|\phi_\alpha|\le K\|t\|\epsilon_\alpha$ by \eqref{eq:eps-q} and
\begin{equation*}
N_1\,t'\Omega^{\circ}_nt=\sum_{\alpha\sim\beta}\phi_\alpha\phi_\beta\,u_\alpha u_\beta .
\end{equation*}
Given $(g,W)$, the product $u_\alpha u_\beta$ is a function of the node shocks and the pair shocks of the units in $\alpha\cup\beta$. Therefore, $\Cov(u_\alpha u_\beta,u_{\alpha'}u_{\beta'}\mid g,W)$ is zero unless $\alpha\cup\beta$ and $\alpha'\cup\beta'$ have a unit in common. By the Cauchy-Schwarz inequality and Assumption~\ref{asm:S}(iii), it is at most $C_u$ in absolute value. Summing over the common unit $v$ gives
\begin{equation*}
\Var\Big(\sum_{\alpha\sim\beta}\phi_\alpha\phi_\beta\,u_\alpha u_\beta\ \Big|\ g,W\Big)
\le C_u\sum_{v=1}^{n}\Big(\sum_{\alpha\sim\beta:\ v\in\alpha\cup\beta}|\phi_\alpha|\,|\phi_\beta|\Big)^2 .
\end{equation*}
We bound the inner sum for a fixed unit $v$. The unit $v$ belongs to $\alpha$ or to $\beta$, and the two cases are symmetric. Hence,
\begin{align*}
\sum_{\alpha\sim\beta:\ v\in\alpha\cup\beta}|\phi_\alpha|\,|\phi_\beta|
&\le2\sum_{\alpha\ni v}|\phi_\alpha|\sum_{\beta\sim\alpha}|\phi_\beta|\\
&\le2K^2\|t\|^2\sum_{\alpha\ni v}\epsilon_\alpha\sum_{\beta\sim\alpha}\epsilon_\beta\\
&\le C\|t\|^2,
\end{align*}
where the last inequality uses \eqref{eq:cluster-row} for the sum over $\beta$ and \eqref{eq:eps-row} for the sum over $\alpha$. Therefore,
\begin{equation*}
\Var\Big(\sum_{\alpha\sim\beta}\phi_\alpha\phi_\beta\,u_\alpha u_\beta\ \Big|\ g,W\Big)\le C\,n\,\|t\|^4 .
\end{equation*}
After division by $N_1^2$,
\begin{equation*}
\Var\big(t'\Omega^{\circ}_nt\mid g,W\big)\le\frac{C\,n\,\|t\|^4}{N_1^2}\le\frac{C\|t\|^4}{N_1}.
\end{equation*}
We apply this bound and Chebyshev's inequality with $t$ equal to the two unit vectors and to their sum, which gives every entry of the symmetric matrix $\Omega^{\circ}_n$. With Lemma~\ref{prop:designLLN}, this gives
\begin{align*}
\Omega^{\circ}_n-\Omega^{g}_{S,n}&=O_p\big(N_1^{-1/2}\big),\\
\Omega^{g}_{S,n}-\Omega_{S,n}&=O_p\big(N_1^{-1/2}\big),\\
\Omega^{\circ}_n-\Omega_{S,n}&=O_p\big(N_1^{-1/2}\big).
\end{align*}

\emph{Step 2. The feasible variance estimator.} Let $\hat c$, $\hat\Pi$, and $\mathcal E_{1n}$ be as in the proof of Theorem~\ref{thm:consistency}, so that $\tilde Y_\alpha-\tilde R_\alpha'\theta_2=u_\alpha-X_\alpha'\hat c$ and $\tilde R_\alpha=R_\alpha-\hat\Pi X_\alpha$. We first compare the residual with the shock. The residual of Step~4 of the procedure is
\begin{align*}
\hat e_\alpha&=\tilde Y_\alpha-\tilde R_\alpha'\hat\theta_2\\
&=\big(\tilde Y_\alpha-\tilde R_\alpha'\theta_2\big)-\tilde R_\alpha'(\hat\theta_2-\theta_2)\\
&=u_\alpha+d_\alpha,
\end{align*}
with
\begin{align*}
d_\alpha&=-X_\alpha'\hat c-\big(R_\alpha-\hat\Pi X_\alpha\big)'(\hat\theta_2-\theta_2),\\
|d_\alpha|&\le\delta_n\,\big(1+\|R_\alpha\|\big),\\
\delta_n&=C\,\|\hat c\|+\big(1+C\,\|\hat\Pi\|\big)\,\|\hat\theta_2-\theta_2\| .
\end{align*}
By \eqref{eq:chat-rate}, \eqref{eq:Pihat-rate}, and Theorem~\ref{thm:consistency}, $\delta_n=o_p(1)$.

We then compare the scores. Let $\hat s_\alpha=q_\alpha(\hat\theta_1)\,\hat e_\alpha$, $\omega_\alpha=1+|u_\alpha|+\|R_\alpha\|$, and $\delta_n'=\delta_n+\|\hat\theta_1-\theta_1\|$, so that $|\hat e_\alpha|\le(1+\delta_n)\,\omega_\alpha$. On $\mathcal E_{1n}$, Lemma~\ref{lem:fbounds}(c) and \eqref{eq:q-mvt} give $\|q_\alpha(\hat\theta_1)-q_\alpha\|\le C\,\|\hat\theta_1-\theta_1\|\,\epsilon_\alpha$. Therefore,
\begin{align*}
\|s_\alpha\|&=\|q_\alpha\|\,|u_\alpha|\le C\,\epsilon_\alpha\,\omega_\alpha,\\
\|\hat s_\alpha-s_\alpha\|&\le\|q_\alpha(\hat\theta_1)-q_\alpha\|\,|\hat e_\alpha|+\|q_\alpha\|\,|d_\alpha|\\
&\le C\,\delta_n'\,(1+\delta_n)\,\epsilon_\alpha\,\omega_\alpha .
\end{align*}
By the identity of Step~1, which also holds for the scores $\hat s_\alpha$,
\begin{align*}
N_1\big\|\hat\Omega-\Omega^{\circ}_n\big\|
&=\Big\|\sum_{\alpha\sim\beta}\big(\hat s_\alpha\hat s_\beta'-s_\alpha s_\beta'\big)\Big\|\\
&\le\sum_{\alpha\sim\beta}\Big\{2\,\|\hat s_\alpha-s_\alpha\|\,\|s_\beta\|+\|\hat s_\alpha-s_\alpha\|\,\|\hat s_\beta-s_\beta\|\Big\}\\
&\le C\,\delta_n'\,(1+\delta_n')^3\sum_{\alpha\sim\beta}\epsilon_\alpha\,\epsilon_\beta\,\omega_\alpha\,\omega_\beta .
\end{align*}

It remains to bound the last sum. Given $(g,W)$ and the node shocks, $C_{ij}$ is a sum of independent indicators with means $p^{\xi}_{ik}p^{\xi}_{jk}$. Therefore, by \eqref{eq:eps-p} and \eqref{eq:eps-tri},
\begin{equation*}
\E\big[C_{ij}^2\mid g,W\big]\le\sum_{k\ne i,j}\epsilon_{ik}\,\epsilon_{jk}+\Big(\sum_{k\ne i,j}\epsilon_{ik}\,\epsilon_{jk}\Big)^2\le C .
\end{equation*}
With the bound on the fourth moment of the outcome shock, the Cauchy-Schwarz inequality, and \eqref{eq:cluster-count}, this gives
\begin{align*}
\E\big[\omega_\alpha^2\mid g,W\big]&\le C,\\
\E\big[\omega_\alpha\,\omega_\beta\mid g,W\big]&\le C,\\
\E\Big[\sum_{\alpha\sim\beta}\epsilon_\alpha\,\epsilon_\beta\,\omega_\alpha\,\omega_\beta\ \Big|\ g,W\Big]&\le C\sum_{\alpha\sim\beta}\epsilon_\alpha\,\epsilon_\beta\le CN_1 .
\end{align*}
By Markov's inequality, the last sum is $O_p(N_1)$. Hence, with Step~1,
\begin{align*}
\hat\Omega-\Omega^{\circ}_n&=O_p(\delta_n')=o_p(1),\\
\hat\Omega-\Omega_{S,n}&=o_p(1).
\end{align*}

\emph{Step 3. The statistic.} By Step~1 of the proof of Theorem~\ref{thm:consistency}, $\hat K^{-1}-K_n^{-1}=o_p(1)$, and $\|\hat K^{-1}\|$ and $\|K_n^{-1}\|$ are bounded with probability approaching one. Moreover, $\|\Omega_{S,n}\|\le C$, and $\hat\Omega-\Omega_{S,n}=o_p(1)$ by Step~2. Therefore,
\begin{align*}
\hat V-V_n
&=\hat K^{-1}\,\hat\Omega\,\hat K^{-1\prime}-K_n^{-1}\,\Omega_{S,n}\,K_n^{-1}\\
&=\big(\hat K^{-1}-K_n^{-1}\big)\,\hat\Omega\,\hat K^{-1\prime}+K_n^{-1}\,\big(\hat\Omega-\Omega_{S,n}\big)\,\hat K^{-1\prime}+K_n^{-1}\,\Omega_{S,n}\,\big(\hat K^{-1}-K_n^{-1}\big)'\\
&=o_p(1).
\end{align*}
The eigenvalues of $V_n$ lie in a fixed compact subset of $(0,\infty)$ with probability approaching one, by Step~2 of the proof of Theorem~\ref{thm:asy}. Hence, $\hat V$ is positive definite with probability approaching one. The inverse square root is uniformly continuous on the symmetric matrices with eigenvalues in a compact subset of $(0,\infty)$, so that $\hat V^{-1/2}-V_n^{-1/2}=o_p(1)$. Since $\sqrt{N_1}(\hat\theta_2-\theta_2)=O_p(1)$, Theorem~\ref{thm:asy} gives
\begin{align*}
\hat V^{-1/2}\,\sqrt{N_1}\,(\hat\theta_2-\theta_2)
&=V_n^{-1/2}\,\sqrt{N_1}\,(\hat\theta_2-\theta_2)+\big(\hat V^{-1/2}-V_n^{-1/2}\big)\,\sqrt{N_1}\,(\hat\theta_2-\theta_2)\\
&=V_n^{-1/2}\,\sqrt{N_1}\,(\hat\theta_2-\theta_2)+o_p(1)\\
&\Rightarrow N(0,I_2).
\end{align*}
\end{proof}

\subsection{Lemmas for Section~\ref{sec:estimation}}\label{app:proofs:lemmas}

This subsection states and proves the lemmas that the proofs of Appendix~\ref{app:proofs:est} use. Lemma~\ref{lem:fbounds} bounds the instruments. Lemma~\ref{prop:cltS} gives the variance of $S_n$ given the assignment and a central limit theorem given the assignment. Lemmas~\ref{lem:exchange} and~\ref{prop:designLLN} give a law of large numbers over the assignment. Lemma~\ref{lem:matrix-var} bounds the variance of the matrix given the assignment.

\begin{lemma}[Instrument bounds]\label{lem:fbounds}
Let Assumptions~\ref{asm:S} and~\ref{asm:R}(i) hold with uniform design and $T_{ij}=C_{ij}$. There is a constant $K$, depending on $m$ and $a_{\max}$ but not on $n$, such that for $n$ large and every assignment $g\in\cG(m)$ the following hold.
\begin{enumerate}
\item[(a)] The instruments satisfy
\[
\|q_{ij}\|\le
\begin{cases}
K   & \text{if } Z_{ij}=1,\\
K/n & \text{if } Z_{ij}=0,
\end{cases}
\]
and
\[
\max_i\sum_{j\ne i}\|q_{ij}\|\le mK,
\qquad
\sum_{i<j}\|q_{ij}\|^2\le 2K^2N_1.
\]
\item[(b)] If $g'$ is obtained from $g$ by exchanging the groups of two
units, then $\sum_{i<j}\|q_{ij}(g')-q_{ij}(g)\|\le K$.
\item[(c)] Under Assumption~\ref{asm:R}(ii), the bounds in (a) hold for $q_{ij}(\tilde\theta_1)$ and its first two derivatives with respect to $\tilde\theta_1$, uniformly over $\tilde\theta_1\in\mathcal N$, with $K$ replaced by a constant $K_c$ that depends only on $m$, $a_{\max}$, and the constant $C$ in Assumption~\ref{asm:R}(ii).
\end{enumerate}
\end{lemma}

\begin{proof}
The proof proceeds in five steps. Step~1 bounds the link response and the weights. Step~2 uses these bounds to control the three components of the exposure instrument. Step~3 combines the bounds on the link and exposure instruments and sums over pairs to prove part~(a). Step~4 uses part~(a) to bound the change in the instruments when two units exchange groups, proving part~(b). Step~5 extends both results to the instruments and their first two derivatives uniformly over $\mathcal N$, proving part~(c). Throughout the proof, sums over $k$ are over the third parties $k\ne i,j$ of the pair $(i,j)$.

\emph{Step 1. Bounds on the weights.}
Let $b_k$, $d_k$, and $h_k$ be the weights in \eqref{eq:weights}.
To bound these weights, we first express the co-link probabilities
in terms of the link probabilities conditional on the node shocks.
Recall that
\[
\psi_k^{zz'}=P\big(L_{ik}(z)=1,L_{jk}(z')=1\mid W\big).
\]
The two potential links may be dependent because they share the node
shock $\xi_k$. Under Assumption~\ref{asm:S}, conditional on $W$ and
the node shocks $\xi_i$, $\xi_j$, and $\xi_k$, the two potential links
depend only on the independent pair shocks $\xi_{ik}$ and $\xi_{jk}$,
respectively. Hence, by the law of iterated expectations,
\begin{align*}
\psi_k^{zz'}
&=\E\big[P\big(L_{ik}(z)=1,L_{jk}(z')=1
   \mid W,\xi_i,\xi_j,\xi_k\big)\mid W\big]\\
&=\E\big[P\big(L_{ik}(z)=1\mid W,\xi_i,\xi_k\big)
   P\big(L_{jk}(z')=1\mid W,\xi_j,\xi_k\big)\mid W\big]\\
&=\E\big[p^\xi_{ik}(z)\,p^\xi_{jk}(z')\mid W\big].
\end{align*}
By Assumption~\ref{asm:R}(i), $p^\xi_{ik}(0)$ and $p^\xi_{jk}(0)$
are at most $a_{\max}/n$. Both $p^\xi_{ik}(1)$ and $p^\xi_{jk}(1)$
are at most one. It follows that
\begin{align*}
0&\le\psi^{00}_{k}\le a_{\max}^2/n^2,\\
0&\le\psi^{10}_{k},\ \psi^{01}_{k}\le a_{\max}/n,\\
0&\le\psi^{11}_{k}\le1.
\end{align*}
For $n\ge a_{\max}$, the first three probabilities all lie in
$[0,a_{\max}/n]$. Therefore,
\begin{equation}\label{eq:weight-bounds}
\begin{aligned}
|b_k|&=\big|\psi_k^{10}-\psi_k^{00}\big|
\le a_{\max}/n,\\
|d_k|&=\big|\psi_k^{01}-\psi_k^{00}\big|
\le a_{\max}/n,\\
|h_k|&=\big|\psi_k^{11}-\psi_k^{10}-\psi_k^{01}+\psi_k^{00}\big|
\le 2,\\
|\gamma_{ij}|&=\big|p_{ij}(1)-p_{ij}(0)\big|
\le 1.
\end{aligned}
\end{equation}

\emph{Step 2. The three components of the exposure instrument.} 
Let $A_i=\sum_k b_k Z_{ik}$, $A_j=\sum_k d_k Z_{jk}$, and
$B=Z_{ij}\sum_k h_k Z_{ik}$.
We rewrite the exposure instrument in Proposition~\ref{prop:closed} as
\begin{equation}\label{eq:qT-expand}
q_{T,ij}=\big(A_i-\Epi A_i\big)+\big(A_j-\Epi A_j\big)
+\big(B-\Epi B\big).
\end{equation}
At most $m-1$ third parties share a group with $i$, and at most $m-2$ share a group with both $i$ and $j$. Therefore, by
\eqref{eq:weight-bounds} and \eqref{eq:design-constants},
\begin{align*}
|A_i|&\le (m-1)\frac{a_{\max}}{n},
& |\Epi A_i|&=c_1\Big|\sum_k b_k\Big|\le\frac{m a_{\max}}{n},\\
|B|&\le 2(m-2)Z_{ij},
& |\Epi B|&=c_2\Big|\sum_k h_k\Big|\le\frac{2m^2}{n},
\end{align*}
and $A_j$ satisfies the same bounds as $A_i$.

\emph{Step 3. Part (a).} 
For a same-group pair, $q_{Z,ij}=1-c_1$, and the bounds of Step~2 give
\begin{align*}
|q_{Z,ij}|&\le 1,\\
|q_{T,ij}|&\le\frac{4m a_{\max}}{n}+2(m-2)+\frac{2m^2}{n}.
\end{align*}
For a cross-group pair, $B=0$ and $q_{Z,ij}=-c_1$, so that
\begin{align*}
|q_{Z,ij}|&\le\frac{m}{n},\\
|q_{T,ij}|&\le\frac{4m a_{\max}}{n}+\frac{2m^2}{n}.
\end{align*}
Since $q_{L,ij}=\gamma_{ij}q_{Z,ij}$ with $|\gamma_{ij}|\le 1$, there exists a constant $K_a$, depending only on $m$ and $a_{\max}$, such that for every assignment $g$,
\[
\|q_{ij}\|\le
\begin{cases}
K_a   & \text{if } Z_{ij}=1,\\
K_a/n & \text{if } Z_{ij}=0.
\end{cases}
\]
A unit has $m-1$ same-group partners and $n-m$ cross-group partners. There are $N_1=n(m-1)/2$ same-group pairs and $N-N_1=n(n-m)/2$ cross-group pairs, where $N=n(n-1)/2$ is the total number of pairs. Therefore,
\begin{align*}
\max_i\sum_{j\ne i}\|q_{ij}\|
&\le (m-1)K_a+(n-m)\frac{K_a}{n}\le mK_a,\\
\sum_{i<j}\|q_{ij}\|^2
&\le N_1K_a^2+(N-N_1)\frac{K_a^2}{n^2}\\
&=N_1K_a^2+\frac{n-m}{2n}K_a^2\le 2K_a^2N_1.
\end{align*}

\emph{Step 4. Part (b).} 
Let $g'$ be obtained from $g$ by exchanging the groups of units $u$ and $v$. If $g(u)=g(v)$, nothing changes. Otherwise, let $\cB_u$ and $\cB_v$ be their groups under $g$, and let $\mathcal V=\cB_u\cup\cB_v$, a set of $2m$ units. The same-group indicators that differ between $g$ and $g'$ are $Z_{uk}$ and $Z_{vk}$ for $k\in\mathcal V\setminus\{u,v\}$. The instruments of a pair $(i,j)$ depend on the assignment only through $Z_{ij}$, $(Z_{ik})_{k\ne i,j}$, and $(Z_{jk})_{k\ne i,j}$. Therefore, they are unchanged unless at least one of $i$ and $j$ lies in $\mathcal V$. We consider two cases.
\begin{enumerate}
\item[\emph{Case 1.}] Both $i$ and $j$ lie in $\mathcal V$. There are $\binom{2m}{2}=m(2m-1)$ such pairs. By Step~3,
\[
\|q_{ij}(g')-q_{ij}(g)\|
\le \|q_{ij}(g')\|+\|q_{ij}(g)\|\le 2K_a.
\]
\item[\emph{Case 2.}] Exactly one of $i$ and $j$ lies in $\mathcal V$. There are $2m(n-2m)$ such pairs. Each is a cross-group pair under both assignments. Hence, by Step~3,
\[
\|q_{ij}(g')-q_{ij}(g)\|
\le \|q_{ij}(g')\|+\|q_{ij}(g)\|\le \frac{2K_a}{n}.
\]
\end{enumerate}
Summing over the two cases gives
\begin{align*}
\sum_{i<j}\|q_{ij}(g')-q_{ij}(g)\|
&\le m(2m-1)\,2K_a+2m(n-2m)\,\frac{2K_a}{n}\\
&\le 2m(2m+1)K_a=:K_b.
\end{align*}
Both $K_a$ and $K_b$ depend only on $m$ and $a_{\max}$. Taking $K=\max\{K_a,K_b\}$ establishes parts (a) and (b).

\emph{Step 5. Part (c).} 
Recall from Proposition~\ref{prop:closed} that, for a generic formation parameter $\tilde\theta_1$, 
\begin{align*}
q_{L,ij}(\tilde\theta_1)
&=\gamma_{ij}(\tilde\theta_1)(Z_{ij}-c_1),\\
q_{T,ij}(\tilde\theta_1)
&=\sum_k\Big\{b_k(\tilde\theta_1)(Z_{ik}-c_1)
+d_k(\tilde\theta_1)(Z_{jk}-c_1)\\
&\hspace{3.5em}+h_k(\tilde\theta_1)(Z_{ij}Z_{ik}-c_2)\Big\}.
\end{align*}
The instruments are linear in the link response and the weights, and their coefficients do not depend on $\tilde\theta_1$. Differentiating these expressions gives, for $r=1,2$,
\begin{align*}
\partial^{r}_{\tilde\theta_1} q_{L,ij}(\tilde\theta_1)
&=\partial^{r}_{\tilde\theta_1}\gamma_{ij}(\tilde\theta_1)(Z_{ij}-c_1),\\
\partial^{r}_{\tilde\theta_1} q_{T,ij}(\tilde\theta_1)
&=\sum_k\Big\{\partial^{r}_{\tilde\theta_1} b_k(\tilde\theta_1)(Z_{ik}-c_1)
+\partial^{r}_{\tilde\theta_1} d_k(\tilde\theta_1)(Z_{jk}-c_1)
+\partial^{r}_{\tilde\theta_1} h_k(\tilde\theta_1)(Z_{ij}Z_{ik}-c_2)\Big\}.
\end{align*}
With $\partial^{0}_{\tilde\theta_1}$ denoting the identity, Assumption~\ref{asm:R}(ii) gives, for $r\in\{0,1,2\}$ and every $\tilde\theta_1\in\mathcal N$,
\begin{align*}
\|\partial^{r}_{\tilde\theta_1} b_k(\tilde\theta_1)\|,\ \|\partial^{r}_{\tilde\theta_1} d_k(\tilde\theta_1)\|&\le C/n,\\
\|\partial^{r}_{\tilde\theta_1}\gamma_{ij}(\tilde\theta_1)\|,\ \|\partial^{r}_{\tilde\theta_1} h_k(\tilde\theta_1)\|&\le C.
\end{align*}
These bounds have the same orders as those in \eqref{eq:weight-bounds}. Since differentiation leaves the assignment indicators and design constants unchanged, the arguments of Steps~2 and~3 apply to $\partial^{r}_{\tilde\theta_1} q_{ij}(\tilde\theta_1)$ for all three values of $r$, uniformly over $\tilde\theta_1\in\mathcal N$. Thus, the bounds in (a) hold with $K$ replaced by a common constant $K_c$ that depends only on $m$, $a_{\max}$, and the constant $C$ in Assumption~\ref{asm:R}(ii). This proves part~(c).
\end{proof}

Lemma~\ref{lem:fbounds}(a) explains the normalization by $N_1$. The cross-group pairs are of order $n^2$ in number, but their instruments are of order $1/n$, so their squared instruments add up to a bounded amount. The $N_1$ same-group pairs therefore carry the score. The same part of the lemma bounds the sum of the instruments of every unit, so no single unit dominates the score.

The next lemma treats the sum $S_n$ of \eqref{eq:AB} given the assignment. Recall from Section~\ref{sec:estimation:generated} that $u^{i}_{ij}=\E[u_{ij}\mid\xi_i,W]$, $u^{j}_{ij}=\E[u_{ij}\mid\xi_j,W]$, and $r_{ij}=u_{ij}-u^{i}_{ij}-u^{j}_{ij}$.

\begin{lemma}[The score given the assignment]\label{prop:cltS}
Under uniform design, let Assumptions~\ref{asm:O1}, \ref{asm:O3}, \ref{asm:S}, and~\ref{asm:R} hold, and let $T_{ij}=C_{ij}$.
\begin{enumerate}
\item[(i)] \emph{Variance.} The variance of $S_n$ given the assignment is
\[
\Var(S_n\mid g,W)=\sum_i\sum_{j\ne i}\sum_{j'\ne i}q_{ij}q_{ij'}'\,\Cov\big(u^{i}_{ij},u^{i}_{ij'}\,\big|\,W\big)+\sum_{i<j}q_{ij}q_{ij}'\,\E[r_{ij}^2\mid W],
\]
and $\|\Var(S_n\mid g,W)\|\le CN_1$ for a constant $C$ that does not depend on $n$ or on the assignment.
\item[(ii)] \emph{Conditional central limit theorem.} Let $\Omega^{g}_{S,n}=N_1^{-1}\Var(S_n\mid g,W)$. For every $B<\infty$, with $\mathrm i=\sqrt{-1}$,
\[
\sup_{\|t\|\le B}\ \sup_{g\in\cG(m)}\ \Big|\,\E\Big[\exp\big(\mathrm i\,N_1^{-1/2}\,t'S_n\big)\,\Big|\,g,W\Big]-\exp\Big(-\tfrac12\,t'\,\Omega^{g}_{S,n}\,t\Big)\Big|\to0,
\]
uniformly in $W$.
\end{enumerate}
\end{lemma}

The variance has two parts. The first part is the node component of the outcome shock, which makes pairs that share a unit dependent. This part is weighted by the row sums of the instruments. The second part is the pair component of the outcome shock. No link shock appears in the variance, because the realized link and the realized exposure are regressors, and the residual is free of them. Part (ii) says that, given the assignment, $S_n$ is approximately normal with its own conditional variance, whether or not that variance has full rank. The proof is a martingale argument in which units are revealed one at a time. The argument relies on the bounded row sums of Lemma~\ref{lem:fbounds}(a), which ensure that no unit carries a non-negligible share of the variance.

\begin{proof}
Throughout this proof, $(g,W)$ is fixed, and all expectations are conditional on it. 

We first give the moments of the shocks. By Assumption~\ref{asm:S}, the shocks are independent of $g$ given $W$, so their moments given $(g,W)$ are equal to their moments given $W$. Hence, by Assumption~\ref{asm:O3},
\begin{equation*}
\E[u_{ij}]=\E[u_{ij}\mid W]=0.
\end{equation*}
For the fourth moments, recall that $u^{i}_{ij}=\E[u_{ij}\mid\xi_i,W]$. Since $x\mapsto x^4$ is convex, the conditional Jensen inequality and the law of iterated expectations give
\begin{align*}
\E\big[(u^{i}_{ij})^4\big]
&=\E\big[\big(\E[u_{ij}\mid\xi_i,W]\big)^4\big]\\
&\le\E\big[\E[u_{ij}^4\mid\xi_i,W]\big]\\
&=\E[u_{ij}^4]\le C_u,
\end{align*}
where the last inequality is Assumption~\ref{asm:S}(iii). The same bound holds for $u^{j}_{ij}$. By convexity, we also have $(a+b+c)^4\le27(a^4+b^4+c^4)$. Therefore,
\begin{align*}
\E[r_{ij}^4]
&=\E\big[(u_{ij}-u^{i}_{ij}-u^{j}_{ij})^4\big]\\
&\le27\,\Big\{\E[u_{ij}^4]+\E\big[(u^{i}_{ij})^4\big]+\E\big[(u^{j}_{ij})^4\big]\Big\}\\
&\le81\,C_u.
\end{align*}

\emph{Step 1. Representation and variance.} We collect the terms of $S_n$ that depend on the node shock of unit $i$ in
\begin{equation*}
\zeta_i=\sum_{j\ne i}q_{ij}\,u^{i}_{ij}\in\mathbb R^2 .
\end{equation*}
Substituting $u_{ij}=u^{i}_{ij}+u^{j}_{ij}+r_{ij}$ in \eqref{eq:AB} gives
\begin{align*}
S_n&=\sum_{i<j}q_{ij}\,\big(u^{i}_{ij}+u^{j}_{ij}\big)+\sum_{i<j}q_{ij}\,r_{ij}\\
&=\sum_i\sum_{j\ne i}q_{ij}\,u^{i}_{ij}+\sum_{i<j}q_{ij}\,r_{ij}\\
&=\sum_i\zeta_i+\sum_{i<j}q_{ij}\,r_{ij}.
\end{align*}
Each term has mean zero, because $\E[u^{i}_{ij}]=\E[u_{ij}]=0$ and
\begin{equation}\label{eq:r-mean}
\begin{aligned}
\E[r_{ij}\mid\xi_i]&=\E[u_{ij}\mid\xi_i]-u^{i}_{ij}-\E\big[u^{j}_{ij}\big]=0,\\
\E[r_{ij}\mid\xi_j]&=\E[u_{ij}\mid\xi_j]-\E\big[u^{i}_{ij}\big]-u^{j}_{ij}=0.
\end{aligned}
\end{equation}
The first line uses that $u^{j}_{ij}$ is a function of $\xi_j$, which is independent of $\xi_i$. The second line uses the same argument with the two units exchanged. 

To compute the variance of $S_n$, we need the covariances between its terms. Since the terms have mean zero, these covariances are the expectations of their products. There are three kinds of products, and all of them have mean zero.
\begin{enumerate}
\item[(1)] \emph{Two node parts.} Under Assumption~\ref{asm:S}, $\zeta_i$ is a function of $\xi_i$. Hence, $\zeta_i$ and $\zeta_{i'}$ are independent for $i\ne i'$.
\item[(2)] \emph{A node part and a pair term.} If the unit belongs to the pair, then $\E[\zeta_i\,r_{ij}]=\E\big[\zeta_i\,\E[r_{ij}\mid\xi_i]\big]=0$, and likewise for $\zeta_j$. If $k\notin\{i,j\}$, then $\zeta_k$ is a function of $\xi_k$ and $r_{ij}$ is a function of $(\xi_i,\xi_j,\xi_{ij})$, so they are independent.
\item[(3)] \emph{Two pair terms.} If the two pairs have the unit $i$ in common, then $r_{ij}$ and $r_{ik}$ are independent given $\xi_i$. Hence, $\E[r_{ij}r_{ik}]=\E\big[\E[r_{ij}\mid\xi_i]\,\E[r_{ik}\mid\xi_i]\big]=0$. If the two pairs have no unit in common, then the two terms are independent.
\end{enumerate}
Therefore, the variance of $S_n$ is the sum of the variances of the individual terms,
\begin{align*}
\Var(S_n\mid g,W)
&=\sum_i\Var(\zeta_i\mid g,W)+\sum_{i<j}\Var(q_{ij}\,r_{ij}\mid g,W)\\
&=\sum_i\sum_{j\ne i}\sum_{j'\ne i}q_{ij}q_{ij'}'\,\Cov\big(u^{i}_{ij},u^{i}_{ij'}\,\big|\,g,W\big)+\sum_{i<j}q_{ij}q_{ij}'\,\E[r_{ij}^2\mid g,W]\\
&=\sum_i\sum_{j\ne i}\sum_{j'\ne i}q_{ij}q_{ij'}'\,\Cov\big(u^{i}_{ij},u^{i}_{ij'}\,\big|\,W\big)+\sum_{i<j}q_{ij}q_{ij}'\,\E[r_{ij}^2\mid W].
\end{align*}
The second equality holds because the instruments are functions of $(g,W)$ and $r_{ij}$ has mean zero. The third equality holds because the shocks are independent of $g$ given $W$. This is the display in (i).

We now bound the variance. By the Cauchy-Schwarz inequality and the fourth moments above,
\begin{equation*}
\big|\Cov\big(u^{i}_{ij},u^{i}_{ij'}\,\big|\,W\big)\big|
\le\big\{\E\big[(u^{i}_{ij})^2\mid W\big]\,\E\big[(u^{i}_{ij'})^2\mid W\big]\big\}^{1/2}\le C_u^{1/2}.
\end{equation*}
Moreover, any two of the variables $u^{i}_{ij}$, $u^{j}_{ij}$, and $r_{ij}$ are uncorrelated given $W$, and the three variables add up to $u_{ij}$, so that
\begin{equation*}
\E[r_{ij}^2\mid W]\le\E[u_{ij}^2\mid W]\le\big\{\E[u_{ij}^4\mid W]\big\}^{1/2}\le C_u^{1/2}.
\end{equation*}
Therefore, by Lemma~\ref{lem:fbounds}(a),
\begin{align*}
\big\|\Var(S_n\mid g,W)\big\|
&\le C_u^{1/2}\sum_i\Big(\sum_{j\ne i}\|q_{ij}\|\Big)^2+C_u^{1/2}\sum_{i<j}\|q_{ij}\|^2\\
&\le C_u^{1/2}\,m^2K^2\,n+2\,C_u^{1/2}K^2N_1\\
&\le CN_1,
\end{align*}
where the last inequality uses $n=2N_1/(m-1)$.

\emph{Step 2. Martingale representation.} For every $n$, let $g_n$ be an assignment, let $W_n$ be a value of the characteristics, and let $t_n$ be a vector with $\|t_n\|\le B$. It suffices to show that the difference in (ii) tends to zero along every such sequence $(g_n,W_n,t_n)$. The variables below form a triangular array, because their distributions change with $n$. We write the index $n$ for the martingale and its sums, and we suppress it in $g$, $W$, $t$, $q_{ij}$, $\zeta_i$, and $r_{ij}$. Let $\phi_{ij}=t'q_{ij}$ and $\Xi_n=N_1^{-1/2}t'S_n$. By the Cauchy-Schwarz inequality, $|\phi_{ij}|\le\|t\|\,\|q_{ij}\|$. Therefore, Lemma~\ref{lem:fbounds}(a) gives
\begin{align*}
\max_i\sum_{j\ne i}|\phi_{ij}|&\le mK\,\|t\|,\\
\max_{i\ne j}|\phi_{ij}|&\le K\,\|t\|,\\
\sum_{i<j}\phi_{ij}^2&\le2K^2\,\|t\|^2N_1 .
\end{align*}

We first construct the martingale. For every $n$, we order the units $1,\dots,n$ arbitrarily. For $s=0,1,\dots,n$, we let
\begin{equation*}
\cF_{n,s}=\sigma\big(g,W,\{\xi_i\}_{i\le s},\{\xi_{ik}\}_{i<k\le s}\big).
\end{equation*}
That is, time $s$ reveals the node shock of unit $s$ and the pair shocks of all dyads that join $s$ to earlier units. We assign each term of $t'S_n$ to the largest unit index that it involves,
\begin{equation*}
\chi_{n,s}=t'\zeta_s+\sum_{i<s}\phi_{is}\,r_{is},
\end{equation*}
so that $t'S_n=\sum_{s=1}^{n}\chi_{n,s}$ and $\chi_{n,s}$ is $\cF_{n,s}$-measurable. The node part $\zeta_s$ is independent of $\cF_{n,s-1}$ with mean zero, and the conditional distribution of $r_{is}$ given $\cF_{n,s-1}$ depends only on $\xi_i$. Therefore,
\begin{equation*}
\E[\chi_{n,s}\mid\cF_{n,s-1}]=\E[t'\zeta_s]+\sum_{i<s}\phi_{is}\,\E[r_{is}\mid\xi_i]=0 .
\end{equation*}
Hence, $\{(\chi_{n,s},\cF_{n,s}):1\le s\le n,\ n\ge1\}$ is a martingale difference array. By (i), the variance of its $n$th row sum is
\begin{equation*}
s_n^2:=\sum_{s=1}^{n}\E\big[\chi_{n,s}^2\big]=t'\,\Var(S_n\mid g,W)\,t=N_1\,t'\Omega^{g}_{S,n}\,t\le CB^2N_1.
\end{equation*}
Part (ii) concerns the difference between the characteristic function of $N_1^{-1/2}S_n$ at $t$ and that of the normal distribution with variance $\Omega^{g}_{S,n}$,
\begin{equation*}
\E\Big[\exp\big(\mathrm i\,N_1^{-1/2}\,t'S_n\big)\,\Big|\,g,W\Big]-\exp\Big(-\tfrac12\,t'\,\Omega^{g}_{S,n}\,t\Big).
\end{equation*}
We rewrite the two terms. By the definition of $\Xi_n$ and the definition of $s_n^2$,
\begin{align*}
N_1^{-1/2}\,t'S_n&=\Xi_n,\\
t'\,\Omega^{g}_{S,n}\,t&=\frac{s_n^2}{N_1}.
\end{align*}
Since all expectations in this proof are conditional on $(g,W)$, the difference is equal to
\begin{equation}\label{eq:cf-diff}
\E\big[\exp(\mathrm i\,\Xi_n)\big]-\exp\Big(-\frac{s_n^2}{2N_1}\Big).
\end{equation}

We now show that this difference tends to zero. The ratio $s_n^2/N_1$ is bounded. Therefore, every subsequence has a further subsequence along which $s_n^2/N_1\to\sigma^2$ for some $\sigma^2\in[0,CB^2]$, and it suffices to prove the claim along this further subsequence. The second term tends to $\exp(-\sigma^2/2)$. For the first term, we apply Lemma~\ref{lem:mclt} \citep[Corollary~3.1]{hall1980martingale} to $x_{n,s}=N_1^{-1/2}\chi_{n,s}$, whose sum over $s$ is $\Xi_n$. Let $\Gamma_n=\sum_{s=1}^{n}\E[\chi_{n,s}^2\mid\cF_{n,s-1}]$. Steps~3 and~4 show that
\begin{align}
\sum_{s=1}^{n}\E\big[\chi_{n,s}^4\big]&=o\big(N_1^2\big),\label{eq:mclt-lyapunov}\\
\Gamma_n-s_n^2&=o_p(N_1).\label{eq:mclt-variance}
\end{align}
Condition (a) of Lemma~\ref{lem:mclt} follows from \eqref{eq:mclt-lyapunov}. Specifically, since $x^2\,\ind\{|x|>\varepsilon\}\le\varepsilon^{-2}x^4$,
\begin{equation*}
\E\Big[\sum_{s=1}^{n}\E\big[x_{n,s}^2\,\ind\{|x_{n,s}|>\varepsilon\}\,\big|\,\cF_{n,s-1}\big]\Big]
\le\varepsilon^{-2}N_1^{-2}\sum_{s=1}^{n}\E\big[\chi_{n,s}^4\big]\to0,
\end{equation*}
and Markov's inequality gives (a). Condition (b) follows from \eqref{eq:mclt-variance}, because
\begin{equation*}
\sum_{s=1}^{n}\E\big[x_{n,s}^2\mid\cF_{n,s-1}\big]=\frac{\Gamma_n}{N_1}=\frac{s_n^2}{N_1}+o_p(1)\to_p\sigma^2 .
\end{equation*}
Hence, $\Xi_n\Rightarrow N(0,\sigma^2)$, and $\E\exp(\mathrm i\,\Xi_n)\to\exp(-\sigma^2/2)$. Therefore, the difference tends to zero.

\emph{Step 3. Lyapunov condition.} This step proves \eqref{eq:mclt-lyapunov}. 
By convexity, $(a+b)^4\le8(a^4+b^4)$. Applying this bound to the two components of $\chi_{n,s}$ gives
\begin{equation*}
\E\big[\chi_{n,s}^4\big]\le8\,\E\big[(t'\zeta_s)^4\big]+8\,\E\Big[\Big(\sum_{i<s}\phi_{is}\,r_{is}\Big)^4\Big].
\end{equation*}
For the first component, Minkowski's inequality gives
\begin{equation*}
\big\{\E(t'\zeta_s)^4\big\}^{1/4}\le\sum_{j\ne s}|\phi_{sj}|\,\big\{\E\big(u^{s}_{sj}\big)^4\big\}^{1/4}\le C\|t\| .
\end{equation*}
For the second component, we first condition on $\xi_s$. Given $\xi_s$, the variable $r_{is}$ is a function of $(\xi_i,\xi_{is})$. These shocks are independent across $i$, so the variables $r_{is}$ with $i<s$ are independent across $i$ given $\xi_s$. By \eqref{eq:r-mean}, they also satisfy $\E[r_{is}\mid\xi_s]=0$. We expand the fourth power,
\begin{equation*}
\E\Big[\Big(\sum_{i<s}\phi_{is}\,r_{is}\Big)^4\,\Big|\,\xi_s\Big]
=\sum_{i,j,k,l<s}\phi_{is}\phi_{js}\phi_{ks}\phi_{ls}\,\E[r_{is}r_{js}r_{ks}r_{ls}\mid\xi_s].
\end{equation*}
If one of the four indices differs from the other three, then the expectation is zero by independence and the zero mean. The remaining terms are those in which all four indices are equal and those in which the indices form two distinct pairs. There are three ways to form the two pairs. Therefore,
\begin{align*}
\E\Big[\Big(\sum_{i<s}\phi_{is}\,r_{is}\Big)^4\,\Big|\,\xi_s\Big]
&=\sum_{i<s}\phi_{is}^4\,\E[r_{is}^4\mid\xi_s]+3\sum_{\substack{i,j<s\\ i\ne j}}\phi_{is}^2\phi_{js}^2\,\E[r_{is}^2\mid\xi_s]\,\E[r_{js}^2\mid\xi_s]\\
&\le\sum_{i<s}\phi_{is}^4\,\E[r_{is}^4\mid\xi_s]+3\Big(\sum_{i<s}\phi_{is}^2\,\E[r_{is}^2\mid\xi_s]\Big)^2 .
\end{align*}
We now take the expectation over $\xi_s$. For the first term, $\E[r_{is}^4]\le81\,C_u$. For the second term, the Cauchy-Schwarz inequality and the conditional Jensen inequality give
\begin{equation*}
\E\big[\E[r_{is}^2\mid\xi_s]\,\E[r_{js}^2\mid\xi_s]\big]
\le\big\{\E[r_{is}^4]\,\E[r_{js}^4]\big\}^{1/2}\le81\,C_u .
\end{equation*}
Therefore,
\begin{align*}
\E\Big[\Big(\sum_{i<s}\phi_{is}\,r_{is}\Big)^4\Big]
&\le81\,C_u\sum_{i<s}\phi_{is}^4+243\,C_u\Big(\sum_{i<s}\phi_{is}^2\Big)^2\\
&\le C\Big(\sum_{i<s}\phi_{is}^2\Big)^2\\
&\le C\Big(\max_{i\ne s}|\phi_{is}|\sum_{i\ne s}|\phi_{is}|\Big)^2\\
&\le C\,\|t\|^4,
\end{align*}
where the last inequality uses the bounds on $\phi_{ij}$ in Step~2. The constant $C$ depends on $m$, $K$, and $C_u$, but not on $s$, $n$, $t$, or $(g,W)$. Combining the bounds on the two components and summing over $s$ gives
\begin{equation*}
\sum_{s=1}^{n}\E\big[\chi_{n,s}^4\big]\le Cn\,\|t\|^4\le CB^4\,n .
\end{equation*}
Since $n=2N_1/(m-1)$, the right-hand side is of order $N_1$, which is $o(N_1^2)$. This proves \eqref{eq:mclt-lyapunov}.

\emph{Step 4. Conditional variance condition.} We prove \eqref{eq:mclt-variance}. We expand $\chi_{n,s}^2$ and take conditional expectations given $\cF_{n,s-1}$,
\begin{align*}
\E\big[\chi_{n,s}^2\mid\cF_{n,s-1}\big]
&=\E\big[(t'\zeta_s)^2\big]
+2\sum_{i<s}\phi_{is}\,\E\big[t'\zeta_s\,r_{is}\mid\cF_{n,s-1}\big]\\
&\quad+\sum_{i,i'<s}\phi_{is}\phi_{i's}\,\E\big[r_{is}r_{i's}\mid\cF_{n,s-1}\big].
\end{align*}
The first term is not random, because $\zeta_s$ is independent of $\cF_{n,s-1}$. The other two conditional expectations depend on $\cF_{n,s-1}$ only through the node shocks of the earlier units that they involve,
\begin{align*}
\E\big[t'\zeta_s\,r_{is}\mid\cF_{n,s-1}\big]&=\E\big[t'\zeta_s\,r_{is}\mid\xi_i\big]=:\beta_{si}(\xi_i),\\
\E\big[r_{is}r_{i's}\mid\cF_{n,s-1}\big]&=\E\big[r_{is}r_{i's}\mid\xi_i,\xi_{i'}\big].
\end{align*}
Since $s_n^2=\sum_{s=1}^{n}\E[\chi_{n,s}^2]$, subtracting the means gives $\Gamma_n-s_n^2=\Gamma_{n,1}+\Gamma_{n,2}$ with
\begin{align*}
\Gamma_{n,1}&=\sum_{s=1}^{n}\sum_{i,i'<s}\phi_{is}\phi_{i's}\big\{\E[r_{is}r_{i's}\mid\xi_i,\xi_{i'}]-\E[r_{is}r_{i's}]\big\},\\
\Gamma_{n,2}&=2\sum_{s=1}^{n}\sum_{i<s}\phi_{is}\big\{\beta_{si}(\xi_i)-\E[\beta_{si}(\xi_i)]\big\}.
\end{align*}
By Markov's inequality, \eqref{eq:mclt-variance} follows if $\E[\Gamma_{n,1}^2]+\E[\Gamma_{n,2}^2]=o(N_1^2)$.

We start with $\Gamma_{n,1}$, and we split it into the terms with $i=i'$ and the terms with $i\ne i'$. Since $\E[r_{is}r_{i's}]=0$ for $i\ne i'$, this gives $\Gamma_{n,1}=\Gamma_{n,11}+\Gamma_{n,12}$ with
\begin{align*}
\Gamma_{n,11}&=\sum_i\sum_{s>i}\phi_{is}^2\big\{\E[r_{is}^2\mid\xi_i]-\E[r_{is}^2]\big\},\\
\Gamma_{n,12}&=\sum_{i\ne i'}\varsigma_{ii'},
\end{align*}
where
\begin{equation*}
\varsigma_{ii'}=\sum_{s>\max(i,i')}\phi_{is}\phi_{i's}\,\E\big[r_{is}r_{i's}\mid\xi_i,\xi_{i'}\big].
\end{equation*}
Since $\E[\Gamma_{n,1}^2]\le2\,\E[\Gamma_{n,11}^2]+2\,\E[\Gamma_{n,12}^2]$, it suffices to bound the two second moments separately.

The sum $\Gamma_{n,11}$ is a sum of independent mean-zero terms indexed by $i$. Therefore, its second moment is the sum of the second moments of these terms, and
\begin{equation*}
\E\big[\Gamma_{n,11}^2\big]
\le C\sum_i\Big(\sum_{s\ne i}\phi_{is}^2\Big)^2
\le C\|t\|^2\sum_i\sum_{s\ne i}\phi_{is}^2
\le C\|t\|^4N_1 .
\end{equation*}

We turn to $\Gamma_{n,12}$. For $i\ne i'$, \eqref{eq:r-mean} and the independence of the shocks give $\E[r_{is}\mid\xi_s,\xi_{i'},\xi_{i's}]=\E[r_{is}\mid\xi_s]=0$. Since $r_{i's}$ is a function of $(\xi_s,\xi_{i'},\xi_{i's})$, it follows that $\E[\varsigma_{ii'}\mid\xi_{i'}]=0$, and $\E[\varsigma_{ii'}\mid\xi_i]=0$ by the same argument. Therefore, $\varsigma_{ii'}$ and $\varsigma_{jj'}$ are uncorrelated unless $\{i,i'\}=\{j,j'\}$, and
\begin{align*}
\E\big[\Gamma_{n,12}^2\big]
&\le C\sum_{i\ne i'}\Big(\sum_s|\phi_{is}\phi_{i's}|\Big)^2\\
&\le C\|t\|^2\sum_{i,i'}\sum_s|\phi_{is}\phi_{i's}|\\
&=C\|t\|^2\sum_s\Big(\sum_i|\phi_{is}|\Big)^2\\
&\le C\|t\|^4n .
\end{align*}
Both bounds use $\E[r_{is}^4]\le81C_u$ and the bounds on $\phi_{ij}$ in Step~2.

We turn to $\Gamma_{n,2}$. Changing the order of summation gives
\begin{equation*}
\Gamma_{n,2}=2\sum_i\Big\{\sum_{s>i}\phi_{is}\,\beta_{si}(\xi_i)-\E\Big[\sum_{s>i}\phi_{is}\,\beta_{si}(\xi_i)\Big]\Big\}.
\end{equation*}
The $i$th term is a function of $\xi_i$ only and has mean zero. Therefore, the terms are independent, and the second moment of $\Gamma_{n,2}$ is the sum of their second moments,
\begin{align*}
\E\big[\Gamma_{n,2}^2\big]
&=4\sum_i\Var\Big(\sum_{s>i}\phi_{is}\,\beta_{si}(\xi_i)\Big)\\
&\le4\sum_i\E\Big[\Big(\sum_{s>i}\phi_{is}\,\beta_{si}(\xi_i)\Big)^2\Big].
\end{align*}
We first bound the second moment of $\beta_{si}(\xi_i)=\E[t'\zeta_s\,r_{is}\mid\xi_i]$. By Jensen's inequality and then the Cauchy-Schwarz inequality,
\begin{align*}
\E\big[\beta_{si}(\xi_i)^2\big]
&\le\E\big[(t'\zeta_s)^2\,r_{is}^2\big]\\
&\le\big\{\E\big[(t'\zeta_s)^4\big]\,\E\big[r_{is}^4\big]\big\}^{1/2}\\
&\le C\|t\|^2,
\end{align*}
where the last inequality uses $\E[(t'\zeta_s)^4]\le C\|t\|^4$ from Step~3 and $\E[r_{is}^4]\le81C_u$. We next bound the sum over $s$. By the Cauchy-Schwarz inequality with weights $|\phi_{is}|$,
\begin{align*}
\E\Big[\Big(\sum_{s>i}\phi_{is}\,\beta_{si}(\xi_i)\Big)^2\Big]
&\le\Big(\sum_{s>i}|\phi_{is}|\Big)\sum_{s>i}|\phi_{is}|\,\E\big[\beta_{si}(\xi_i)^2\big]\\
&\le C\|t\|^2\Big(\sum_{s\ne i}|\phi_{is}|\Big)^2\\
&\le C\|t\|^4,
\end{align*}
where the last inequality uses $\sum_{s\ne i}|\phi_{is}|\le mK\|t\|$ from Step~2. Summing over the $n$ units gives
\begin{equation*}
\E\big[\Gamma_{n,2}^2\big]\le C\|t\|^4n .
\end{equation*}

Combining the bounds on $\Gamma_{n,1}$ and $\Gamma_{n,2}$ and using $\|t\|\le B$ and $n=2N_1/(m-1)$, we obtain
\begin{equation*}
\E\big[\Gamma_{n,1}^2\big]+\E\big[\Gamma_{n,2}^2\big]\le C\|t\|^4(N_1+n)\le CB^4N_1=o\big(N_1^2\big).
\end{equation*}
This proves \eqref{eq:mclt-variance} and completes the proof of (ii).
\end{proof}

Lemma~\ref{prop:cltS} holds the assignment fixed. Its conditional variance $\Omega^{g}_{S,n}$ depends on the assignment, but the limit theory uses the design mean $\Omega_{S,n}$, which is a function of $W$ only. We therefore need to show that $\Omega^{g}_{S,n}$ is close to $\Omega_{S,n}$ when $g$ is drawn from the design. The proofs need the same result for $\sum_{i<j}q_{ij}\bar R_{ij}'$ and $\sum_{i<j}q_{ij}X_{ij}'$, which are also functions of $(g,W)$. The group assignments of different units are dependent, because the group sizes are fixed. Therefore, a law of large numbers for independent observations does not apply. Instead, Lemma~\ref{lem:exchange} bounds the design variance of a general function of the assignment, and Lemma~\ref{prop:designLLN} applies this bound to the three statistics.

\begin{lemma}[Design variance under exchanges]\label{lem:exchange}
Let $g$ be drawn from uniform design, and let $Q=Q(g,W)$ be a real function of the assignment and the characteristics. Let
\begin{equation*}
c_Q=\max_{g',g''}|Q(g'',W)-Q(g',W)|,
\end{equation*}
where the maximum is over all pairs of assignments in $\cG(m)$ such that $g''$ is obtained from $g'$ by exchanging the groups of two units. Then $\Varpi(Q\mid W)\le n\,c_Q^2$.
\end{lemma}

The number $c_Q$ is the largest change of $Q$ that one exchange can cause. It depends on the function $Q$, and it may depend on $n$ and $W$, but it does not depend on the realized assignment. For the statistics in our proofs, Lemma~\ref{prop:designLLN} shows that $c_Q\le C$ for a constant $C$ that does not depend on $n$ or $W$. Therefore, the design variance of these statistics is at most $Cn$.

\begin{proof}
\emph{Step 1. Martingale differences.} We order the units $1,\dots,n$ arbitrarily, and we reveal their groups one at a time. Let $\cF_0=\sigma(W)$, and for $k=1,\dots,n$ let
\begin{align*}
\cF_k&=\sigma\big(W,g(1),\dots,g(k)\big),\\
d_k&=\Epi[Q\mid\cF_k]-\Epi[Q\mid\cF_{k-1}].
\end{align*}
That is, $\Epi[Q\mid\cF_k]$ is the mean of $Q$ over the design given $W$ and the groups of the first $k$ units, and $d_k$ is the change in this mean when the group of unit $k$ is revealed. Since $Q$ is a function of $(g,W)$, we have $\Epi[Q\mid\cF_n]=Q$. Therefore,
\begin{equation*}
\sum_{k=1}^{n}d_k=\Epi[Q\mid\cF_n]-\Epi[Q\mid\cF_0]=Q-\Epi[Q\mid W].
\end{equation*}
By the law of iterated expectations, $\Epi[d_k\mid\cF_{k-1}]=0$. For $k<l$, $d_k$ is $\cF_{l-1}$-measurable, so that
\begin{equation*}
\Epi[d_kd_l\mid W]=\Epi\big[d_k\,\Epi[d_l\mid\cF_{l-1}]\,\big|\,W\big]=0 .
\end{equation*}
Hence,
\begin{equation*}
\Varpi(Q\mid W)=\Epi\Big[\Big(\sum_{k=1}^{n}d_k\Big)^2\,\Big|\,W\Big]=\sum_{k=1}^{n}\Epi[d_k^2\mid W].
\end{equation*}

\emph{Step 2. Two groups for unit $k$.} We fix $W$ and the groups of units $1,\dots,k-1$. Let $b_r$ be the number of places that are left in group $r$. For a group $r$ with $b_r>0$, let $\cG_r$ be the set of assignments in $\cG(m)$ that have the fixed groups of units $1,\dots,k-1$ and that put unit $k$ in group $r$. Let
\begin{equation*}
\bar Q(r)=\Epi\big[Q\mid W,g(1),\dots,g(k-1),\,g(k)=r\big].
\end{equation*}
Under uniform design, $\bar Q(r)$ is the simple average of $Q(g',W)$ over $g'\in\cG_r$.

We compare two such groups $r\ne r'$. Consider all pairs $(g',l)$ such that $g'\in\cG_r$, $l>k$, and $g'(l)=r'$. Let $g''$ be the assignment obtained from $g'$ by exchanging the groups of units $k$ and $l$. Then $g''\in\cG_{r'}$ and $g''(l)=r$. The same exchange turns $g''$ back into $g'$. Therefore, the map from $(g',l)$ to $(g'',l)$ is one-to-one onto the pairs with $g''\in\cG_{r'}$, $l>k$, and $g''(l)=r$. Every $g'\in\cG_r$ appears in exactly $b_{r'}$ of the pairs $(g',l)$, because the $b_{r'}$ places in group $r'$ are filled by units after $k$. By the same argument, every $g''\in\cG_{r'}$ appears in exactly $b_r$ of the pairs $(g'',l)$. Hence, with $M$ the number of pairs,
\begin{align*}
\bar Q(r)&=\frac1M\sum_{(g',l)}Q(g',W),\\
\bar Q(r')&=\frac1M\sum_{(g',l)}Q(g'',W).
\end{align*}
Since $g''$ is obtained from $g'$ by one exchange,
\begin{equation*}
|\bar Q(r)-\bar Q(r')|\le\frac1M\sum_{(g',l)}|Q(g',W)-Q(g'',W)|\le c_Q .
\end{equation*}

\emph{Step 3. The bound.} By the definition of $\bar Q$, $\Epi[Q\mid\cF_k]=\bar Q(g(k))$. The conditional mean $\Epi[Q\mid\cF_{k-1}]$ is the average of $\bar Q(r)$ over the group of unit $k$, with weights $P(g(k)=r\mid\cF_{k-1})$. Therefore,
\begin{align*}
|d_k|
&=\Big|\bar Q\big(g(k)\big)-\sum_{r:\,b_r>0}P\big(g(k)=r\mid\cF_{k-1}\big)\,\bar Q(r)\Big|\\
&=\Big|\sum_{r:\,b_r>0}P\big(g(k)=r\mid\cF_{k-1}\big)\,\big\{\bar Q\big(g(k)\big)-\bar Q(r)\big\}\Big|\\
&\le\sum_{r:\,b_r>0}P\big(g(k)=r\mid\cF_{k-1}\big)\,\big|\bar Q\big(g(k)\big)-\bar Q(r)\big|\\
&\le c_Q,
\end{align*}
where the second equality holds because the weights add up to one, the first inequality is the triangle inequality, and the last inequality follows from Step~2, which bounds every difference by $c_Q$, and again from the weights adding up to one. By Step~1, $\Varpi(Q\mid W)=\sum_{k=1}^{n}\Epi[d_k^2\mid W]\le n\,c_Q^2$.
\end{proof}

The next lemma applies Lemma~\ref{lem:exchange} to the statistics of the assignment that the proofs use.

\begin{lemma}[Design law of large numbers]\label{prop:designLLN}
Under uniform design, let Assumptions~\ref{asm:O1}, \ref{asm:O3}, \ref{asm:S}, and~\ref{asm:R} hold, and let $T_{ij}=C_{ij}$. Let $P_n$ be any entry of one of the three statistics
\begin{equation*}
\sum_{i<j}q_{ij}X_{ij}',\quad
\sum_{i<j}q_{ij}\bar R_{ij}',\quad
\Var\big(S_n\mid g,W\big).
\end{equation*}
Then $\Varpi(P_n\mid W)\le Cn$ for a constant $C$ that does not depend on $n$ or $W$, and
\begin{equation*}
N_1^{-1}\big\{P_n-\Epi[P_n\mid W]\big\}=O_p\big(N_1^{-1/2}\big).
\end{equation*}
In particular, $\sum_{i<j}q_{ij}X_{ij}'=O_p\big(N_1^{1/2}\big)$ and $\Omega^{g}_{S,n}-\Omega_{S,n}=O_p\big(N_1^{-1/2}\big)$.
\end{lemma}

The lemma says that each of the three statistics, divided by $N_1$, is within $O_p(N_1^{-1/2})$ of its design mean, which is a function of $W$ only.

\begin{proof}
Let $g'$ and $g''$ be two assignments in $\cG(m)$ such that $g''$ is obtained from $g'$ by exchanging the groups of two units. For a function $f$ of $(g,W)$, we write $\Delta f=f(g'',W)-f(g',W)$. Steps~1 to~3 show that $\|\Delta f\|\le C$ for each of the three statistics, where $C$ does not depend on $n$, $W$, or the two assignments. Step~4 then applies Lemma~\ref{lem:exchange}. 

Note that by Lemma~\ref{lem:fbounds}(b),
\begin{equation}\label{eq:Delta-q}
\sum_{i<j}\|\Delta q_{ij}\|\le K .
\end{equation}
For a product of two functions $f_1$ and $f_2$ of $(g,W)$, we use
\begin{equation}\label{eq:Delta-product}
\Delta(f_1f_2')=(\Delta f_1)\,f_2(g'',W)'+f_1(g',W)\,(\Delta f_2)' .
\end{equation}

\emph{Step 1. The statistic $\sum_{i<j}q_{ij}X_{ij}'$.} The covariates $X_{ij}$ do not depend on the assignment, and they are bounded by Assumption~\ref{asm:R}(iii). Therefore, by \eqref{eq:Delta-q},
\begin{align*}
\Big\|\Delta\sum_{i<j}q_{ij}X_{ij}'\Big\|
&=\Big\|\sum_{i<j}(\Delta q_{ij})\,X_{ij}'\Big\|\\
&\le\sum_{i<j}\|\Delta q_{ij}\|\,\|X_{ij}\|\\
&\le C .
\end{align*}

\emph{Step 2. The statistic $\sum_{i<j}q_{ij}\bar R_{ij}'$.} Both factors depend on the assignment. By Definition~\ref{def:instruments}, $q_{ij}=\bar R_{ij}-\Epi[\bar R_{ij}\mid W]$. The second term is a function of $W$ only, so that
\begin{equation*}
\Delta\bar R_{ij}=\Delta q_{ij}.
\end{equation*}
Both factors are also bounded. By Lemma~\ref{lem:fbounds}(a), $\|q_{ij}\|\le K$. By \eqref{eq:eps-p} and \eqref{eq:eps-tri}, for every assignment,
\begin{equation*}
\|\bar R_{ij}\|\le p_{ij}+\bC_{ij}\le1+\sum_{k\ne i,j}\epsilon_{ik}\,\epsilon_{jk}\le C .
\end{equation*}
Therefore, by \eqref{eq:Delta-product} and \eqref{eq:Delta-q},
\begin{align*}
\Big\|\Delta\sum_{i<j}q_{ij}\bar R_{ij}'\Big\|
&\le\sum_{i<j}\|\Delta q_{ij}\|\,\|\bar R_{ij}(g'',W)\|+\sum_{i<j}\|q_{ij}(g',W)\|\,\|\Delta\bar R_{ij}\|\\
&\le(C+K)\sum_{i<j}\|\Delta q_{ij}\|\\
&\le C .
\end{align*}

\emph{Step 3. The statistic $\Var(S_n\mid g,W)$.} By Lemma~\ref{prop:cltS}(i),
\begin{equation*}
\Var(S_n\mid g,W)=\sum_i\sum_{j\ne i}\sum_{j'\ne i}q_{ij}q_{ij'}'\,\Cov\big(u^{i}_{ij},u^{i}_{ij'}\,\big|\,W\big)+\sum_{i<j}q_{ij}q_{ij}'\,\E[r_{ij}^2\mid W].
\end{equation*}
The covariances and the second moments do not depend on the assignment, and by Step~1 of the proof of Lemma~\ref{prop:cltS} they are at most $C_u^{1/2}$ in absolute value. Therefore,
\begin{equation*}
\big\|\Delta\Var(S_n\mid g,W)\big\|
\le C_u^{1/2}\sum_i\sum_{j\ne i}\sum_{j'\ne i}\big\|\Delta(q_{ij}q_{ij'}')\big\|
+C_u^{1/2}\sum_{i<j}\big\|\Delta(q_{ij}q_{ij}')\big\| .
\end{equation*}
We bound the two sums. For the first sum, \eqref{eq:Delta-product} and the bound $\max_i\sum_{j\ne i}\|q_{ij}\|\le mK$ of Lemma~\ref{lem:fbounds}(a) give
\begin{align*}
\sum_i\sum_{j\ne i}\sum_{j'\ne i}\big\|\Delta(q_{ij}q_{ij'}')\big\|
&\le\sum_i\Big(\sum_{j\ne i}\|\Delta q_{ij}\|\Big)\Big(\sum_{j'\ne i}\|q_{ij'}(g'',W)\|\Big)\\
&\quad+\sum_i\Big(\sum_{j\ne i}\|q_{ij}(g',W)\|\Big)\Big(\sum_{j'\ne i}\|\Delta q_{ij'}\|\Big)\\
&\le2mK\sum_i\sum_{j\ne i}\|\Delta q_{ij}\|\\
&=4mK\sum_{i<j}\|\Delta q_{ij}\|\\
&\le4mK^2 .
\end{align*}
For the second sum, \eqref{eq:Delta-product} and $\|q_{ij}\|\le K$ give
\begin{equation*}
\sum_{i<j}\big\|\Delta(q_{ij}q_{ij}')\big\|\le2K\sum_{i<j}\|\Delta q_{ij}\|\le2K^2 .
\end{equation*}
Hence, $\|\Delta\Var(S_n\mid g,W)\|\le C$.

\emph{Step 4. Conclusion.} Let $P_n$ be an entry of one of the three statistics. By Steps~1 to~3, one exchange changes $P_n$ by at most $C$, so that $c_{P_n}\le C$ in Lemma~\ref{lem:exchange}. Therefore,
\begin{equation*}
\Varpi(P_n\mid W)\le n\,c_{P_n}^2\le Cn .
\end{equation*}
Since $n=2N_1/(m-1)$, dividing by $N_1$ gives
\begin{equation*}
\Varpi\big(N_1^{-1}P_n\mid W\big)\le\frac{Cn}{N_1^2}\le\frac{C}{N_1}.
\end{equation*}
By Chebyshev's inequality, $N_1^{-1}\{P_n-\Epi[P_n\mid W]\}=O_p(N_1^{-1/2})$.

We now consider the two particular cases. For the first, $\Epi[q_{ij}\mid W]=0$ and $X_{ij}$ is a function of $W$, so that
\begin{equation*}
\Epi\Big[\sum_{i<j}q_{ij}X_{ij}'\,\Big|\,W\Big]=\sum_{i<j}\Epi[q_{ij}\mid W]\,X_{ij}'=0 .
\end{equation*}
Hence, $\sum_{i<j}q_{ij}X_{ij}'=O_p(N_1^{1/2})$. For the second, $\Omega^{g}_{S,n}=N_1^{-1}\Var(S_n\mid g,W)$, and its design mean is $\Omega_{S,n}$ by \eqref{eq:Omega-n}. Hence, $\Omega^{g}_{S,n}-\Omega_{S,n}=O_p(N_1^{-1/2})$.
\end{proof}

The next lemma bounds the variance of parts (a) and (b) of \eqref{eq:K-parts} given the assignment. Part (a) is a function of $(g,W)$, so this variance is the variance of part (b).

\begin{lemma}[Variance of the matrix given the assignment]\label{lem:matrix-var}
Under uniform design, let Assumptions~\ref{asm:S} and~\ref{asm:R} hold, and let $T_{ij}=C_{ij}$. Then, for every assignment, every entry of $\sum_{i<j}q_{ij}R_{ij}'$ has variance at most $CN_1$ given $(g,W)$.
\end{lemma}

\begin{proof}
Let $\xi_{\mathcal N}=(\xi_1,\dots,\xi_n)$ be the node shocks. Under Assumption~\ref{asm:S}, the links are independent given $(g,W,\xi_{\mathcal N})$ with means $p^{\xi}_{ij}$, so that
\begin{align*}
R^{\xi}_{ij}&:=\E[R_{ij}\mid g,W,\xi_{\mathcal N}]=\big(p^{\xi}_{ij},\,C^{\xi}_{ij}\big)',\\
C^{\xi}_{ij}&=\sum_{k\ne i,j}p^{\xi}_{ik}\,p^{\xi}_{jk}.
\end{align*}
By the law of total variance, entry by entry,
\begin{equation*}
\Var\Big(\sum_{i<j}q_{ij}R_{ij}'\,\Big|\,g,W\Big)
=\underbrace{\E\Big[\Var\Big(\sum_{i<j}q_{ij}R_{ij}'\,\Big|\,g,W,\xi_{\mathcal N}\Big)\,\Big|\,g,W\Big]}_{\text{(A)}}
+\underbrace{\Var\Big(\sum_{i<j}q_{ij}R^{\xi\prime}_{ij}\,\Big|\,g,W\Big)}_{\text{(B)}}.
\end{equation*}
Step~1 bounds (A), and Step~2 bounds (B). Both are at most $CN_1$ in norm.

\emph{Step 1. The variance given the node shocks.} We fix $(g,W,\xi_{\mathcal N})$ and write $\dot L_{ij}=L_{ij}-p^{\xi}_{ij}$. The $\dot L_{ij}$ are independent with mean zero and variance at most $p^{\xi}_{ij}\le\epsilon_{ij}$. The first column of the matrix is $\sum_{i<j}q_{ij}\dot L_{ij}$ up to a constant. By \eqref{eq:eps-q} and \eqref{eq:eps-tot}, its variance has norm at most
\begin{equation*}
\sum_{i<j}\|q_{ij}\|^2\,\epsilon_{ij}\le K^2\sum_{i<j}\epsilon_{ij}^{\,3}\le CN_1 .
\end{equation*}
For the second column, we expand the product of two links around the product of their means. Substituting $L_{ik}=p^{\xi}_{ik}+\dot L_{ik}$ and $L_{jk}=p^{\xi}_{jk}+\dot L_{jk}$ gives
\begin{equation*}
L_{ik}L_{jk}-p^{\xi}_{ik}\,p^{\xi}_{jk}
=\dot L_{ik}\,p^{\xi}_{jk}+p^{\xi}_{ik}\,\dot L_{jk}+\dot L_{ik}\dot L_{jk}.
\end{equation*}
The first two terms are linear in one $\dot L$, and the third term is a product of two. Summing over $k$ and then over the pairs with the weights $q_{ij}$ gives
\begin{align*}
\sum_{i<j}q_{ij}\,\big\{C_{ij}-C^{\xi}_{ij}\big\}
&=\sum_{i<j}q_{ij}\sum_{k\ne i,j}\big(\dot L_{ik}\,p^{\xi}_{jk}+p^{\xi}_{ik}\,\dot L_{jk}\big)
+\sum_{i<j}q_{ij}\sum_{k\ne i,j}\dot L_{ik}\dot L_{jk}.
\end{align*}
We collect the coefficients of each $\dot L_{ik}$ in the first sum. The link between $i$ and $k$ enters this sum in two ways. For a pair $(i,j)$ with third party $k$, its coefficient is $q_{ij}\,p^{\xi}_{jk}$. For a pair $(k,j)$ with third party $i$, its coefficient is $q_{kj}\,p^{\xi}_{ij}$. Therefore,
\begin{align*}
\sum_{i<j}q_{ij}\,\big\{C_{ij}-C^{\xi}_{ij}\big\}&=\sum_{i<k}\omega_{ik}\,\dot L_{ik}+\sum_{i<j}q_{ij}\sum_{k\ne i,j}\dot L_{ik}\dot L_{jk},\\
\omega_{ik}&=\sum_{j\ne i,k}\big(q_{ij}\,p^{\xi}_{jk}+q_{kj}\,p^{\xi}_{ij}\big).
\end{align*}

We show that any two distinct terms on the right-hand side of the first line are uncorrelated. Given $(g,W,\xi_{\mathcal N})$, the variables $\dot L$ of different dyads are independent with mean zero. Therefore, the expectation of a product of these variables is zero if one of the dyads appears in the product exactly once. There are three cases.
\begin{enumerate}
\item[(1)] \emph{Two single terms.} The terms $\dot L_{ik}$ and $\dot L_{i'k'}$ belong to two different dyads, and each dyad appears once.
\item[(2)] \emph{A single term and a product.} The product $\dot L_{ik}\dot L_{jk}$ contains two different dyads. At least one of them is not the dyad of the single term, and it appears once.
\item[(3)] \emph{Two products.} The two dyads $\{i,k\}$ and $\{j,k\}$ of a product determine the third party $k$, which is their common unit, and the pair $\{i,j\}$. Therefore, two distinct products do not contain the same two dyads, and at least one dyad appears once.
\end{enumerate}
Hence, the variance of the sum is the sum of the variances of its terms. The variance of $\dot L_{ik}$ is at most $\epsilon_{ik}$, and, by independence, the variance of $\dot L_{ik}\dot L_{jk}$ is at most $\epsilon_{ik}\,\epsilon_{jk}$.

By \eqref{eq:eps-p}, \eqref{eq:eps-q}, and \eqref{eq:eps-tri},
\begin{equation*}
\|\omega_{ik}\|\le K\sum_{j\ne i,k}\big(\epsilon_{ij}\,\epsilon_{jk}+\epsilon_{kj}\,\epsilon_{ij}\big)\le C\epsilon_{ik}.
\end{equation*}
Hence, the variance of the second column has norm at most
\begin{align*}
\sum_{i<k}\|\omega_{ik}\|^2\,\epsilon_{ik}+\sum_{i<j}\|q_{ij}\|^2\sum_{k\ne i,j}\epsilon_{ik}\,\epsilon_{jk}
&\le C\sum_{i<j}\epsilon_{ij}^{\,3}\\
&\le CN_1 .
\end{align*}
These bounds hold for every value of the node shocks, so (A) is at most $CN_1$ in norm.

\emph{Step 2. The variance over the node shocks.} Given $(g,W)$, the matrix $\sum_{i<j}q_{ij}R^{\xi\prime}_{ij}$ is a function of the independent node shocks $\xi_1,\dots,\xi_n$. Let $\Delta_u$ be the change of a column of this matrix when $\xi_u$ is replaced by an independent copy. By the Efron-Stein inequality \citep{efron1981jackknife}, the variance of every entry is at most
\begin{equation*}
\frac12\sum_{u=1}^{n}\E\big[\|\Delta_u\|^2\mid g,W\big].
\end{equation*}
The replacement changes $p^{\xi}_{ij}$ only if $u\in\{i,j\}$, and both values lie in $[0,\epsilon_{ij}]$. Therefore, in the first column,
\begin{equation*}
\|\Delta_u\|\le\sum_{j\ne u}\|q_{uj}\|\,\epsilon_{uj}\le K\sum_{j\ne u}\epsilon_{uj}^{\,2}\le C .
\end{equation*}
In the second column, $C^{\xi}_{ij}$ changes for a pair that contains $u$, say $(u,j)$, by at most $\sum_k\epsilon_{uk}\epsilon_{jk}\le C\epsilon_{uj}$. For a pair that does not contain $u$, it changes through the single term $k=u$, by at most $\epsilon_{iu}\epsilon_{ju}$. Hence, by \eqref{eq:eps-q}, \eqref{eq:eps-tri}, and \eqref{eq:eps-row},
\begin{align*}
\|\Delta_u\|&\le C\sum_{j\ne u}\|q_{uj}\|\,\epsilon_{uj}+\sum_{i<j;\ i,j\ne u}\|q_{ij}\|\,\epsilon_{iu}\,\epsilon_{ju}\\
&\le CK\sum_{j\ne u}\epsilon_{uj}^{\,2}+K\sum_{i\ne u}\epsilon_{iu}\sum_{j\ne i,u}\epsilon_{ij}\,\epsilon_{ju}\\
&\le C\sum_{i\ne u}\epsilon_{iu}^{\,2}\\
&\le C .
\end{align*}
Therefore, (B) is at most $Cn\le CN_1$ in norm.
\end{proof}

\section{External Results}\label{app:external}

This appendix states a result from the literature that the proofs use. The following lemma is Corollary~3.1 of \citet{hall1980martingale} in the special case where the limit of the conditional variance is a constant. In this case, the $\sigma$-fields $\cF_{n,s}$ need not be nested across $n$ (see the remarks after their corollary, p.~59).

\begin{lemma}[Martingale central limit theorem]\label{lem:mclt}
For every $n$, let $\{(x_{n,s},\cF_{n,s}):1\le s\le k_n\}$ be a square-integrable martingale difference sequence, and let $\sigma^2\in[0,\infty)$ be a constant. Suppose that
\begin{enumerate}
\item[(a)] for every $\varepsilon>0$, $\sum_{s=1}^{k_n}\E\big[x_{n,s}^2\,\ind\{|x_{n,s}|>\varepsilon\}\,\big|\,\cF_{n,s-1}\big]\to_p0$;
\item[(b)] $\sum_{s=1}^{k_n}\E\big[x_{n,s}^2\,\big|\,\cF_{n,s-1}\big]\to_p\sigma^2$.
\end{enumerate}
Then $\sum_{s=1}^{k_n}x_{n,s}\Rightarrow N(0,\sigma^2)$, where $N(0,0)$ is the point mass at zero.
\end{lemma}

\end{appendices}

\end{document}